\documentclass[11pt,a4paper]{article}
\usepackage[T1]{fontenc}
\usepackage[margin=2.5cm]{geometry}
\usepackage{tgtermes}
\usepackage{tgheros}
\usepackage{amsmath,amssymb}
\renewcommand{\hbar}{\hslash}
\usepackage{graphicx}
\usepackage[labelfont=bf,font=small,labelsep=period]{caption}
\usepackage{xcolor}
\usepackage[colorlinks=true,linkcolor={blue!70!black},citecolor={green!45!black},urlcolor={blue!70!black}]{hyperref}
\newcommand{\ue}{U_{\mathrm{eff}}}
\newcommand{\nph}{n_{\mathrm{ph}}}
\newcommand{\chiep}{\chi_{\mathrm{e\text{--}ph}}}
\newcommand{\dev}{\texttt{ibm\_phoenix}}

\renewcommand{\figurename}{Fig.}
\usepackage{titlesec}
\titleformat*{\section}{\sffamily\large\bfseries}\titleformat*{\subsection}{\sffamily\normalsize\bfseries}
\titlespacing*{\section}{0pt}{10pt}{3pt}\titlespacing*{\subsection}{0pt}{8pt}{2pt}
\renewcommand{\textfraction}{0.05}
\makeatletter\let\normalsizeOne\normalsize
\newcommand{\normalsizeTwo}{\@setfontsize\normalsize{9.5}{11.8}\abovedisplayskip 6pt plus 2pt minus 3pt\belowdisplayskip\abovedisplayskip\abovedisplayshortskip 2pt\belowdisplayshortskip 4pt}\makeatother
\makeatletter\newcommand{\normalsizeM}{\@setfontsize\normalsize{8.2}{9.9}\abovedisplayskip 5pt plus 2pt minus 2pt\belowdisplayskip\abovedisplayskip\abovedisplayshortskip 2pt\belowdisplayshortskip 3pt}\makeatother

\title{Polaron quantum Zeno effect and many-body entanglement dynamics\\ on a monitored Hubbard--Holstein quantum simulator}
\author{}
\date{}

\begin{document}
\newgeometry{left=1.7cm,right=1.7cm,top=2.0cm,bottom=2.0cm,columnsep=0.6cm}
\twocolumn[{%
\raggedright
{\linespread{1.0}\sffamily\bfseries\fontsize{22}{27.5}\selectfont Polaron quantum Zeno effect and many-body\\ entanglement dynamics on a monitored\\ Hubbard--Holstein quantum simulator\par}
\vspace{14pt}
{\linespread{1.0}\sffamily\bfseries\fontsize{10}{14}\selectfont Chan Bin Bark$^{1,2}$, Yoonil Koo$^{1}$, Kwang Jun Ahn$^{1,3}$, Youngsun Han$^{4,*}$, Sangmo Cheon$^{1,5,*}$, Youngseok Kim$^{6,*}$ and Moon Jip Park$^{1,5,7,*}$\par}
\vspace{18pt}
}]
\renewcommand{\normalsize}{\normalsizeTwo}\linespread{1.0}\normalsize\setlength{\parskip}{0pt}\emergencystretch=1.5em\captionsetup{font=footnotesize}
\begingroup\renewcommand{\thefootnote}{}\footnotetext{\raggedright\fontsize{7}{8.6}\selectfont $^{1}$Department of Physics, Hanyang University, Seoul 04763, Republic of Korea $^{2}$Department of Physics, The Ohio State University, Columbus, OH 43210, USA $^{3}$Department of Energy Systems Research, Ajou University, Suwon 16499, Republic of Korea $^{4}$Pukyong National University, Busan 48513, Republic of Korea $^{5}$Hanyang Institute for Quantum Science and Quantum Technology, Hanyang University, Seoul 04763, Republic of Korea $^{6}$Department of Electrical and Computer Engineering, The Ohio State University, Columbus, OH 43210, USA $^{7}$Research Institute for Natural Science and High Pressure, Hanyang University, Seoul 04763, Republic of Korea $^{*}$e-mail: youngsun@pknu.ac.kr, sangmocheon@hanyang.ac.kr, kim.10017@osu.edu, moonjippark@hanyang.ac.kr}\endgroup
{\bfseries\noindent 

Electron--phonon interactions govern phenomena in quantum matter, ranging from polaron formation to competing Mott and charge-density-wave (CDW) phases. Directly measuring the electron--phonon entanglement would reveal the quantum origin of these effects, yet it has remained an experimental challenge. Here we realize the Hubbard--Holstein model on a superconducting quantum processor. Our circuit enables simultaneous readout of electrons and phonons combined with controllable mid-circuit monitoring of the phonons. We observe the strong mobility suppression of electrons triggered by the entanglement with the phonon cloud. This phonon-induced quantum Zeno effect explains the mass renormalization of the polaron quasiparticle. Mid-circuit measurements of the phonon number act as an effective quantum eraser of the electron position recorded in the phonons and restore the electron mobility, highlighting the quantum nature of the polaron physics. Extending this protocol to half filling, we observe a nonequilibrium crossover between Mott and CDW orders. Mid-circuit phonon-number measurements then melt the CDW correlations. Our work establishes measurement-controlled quantum simulation as a versatile route to harness entanglement and decoherence in many-body fermion--boson systems.\par}
\vspace{6pt}

\begin{figure*}[t]\centering
\includegraphics[width=\textwidth]{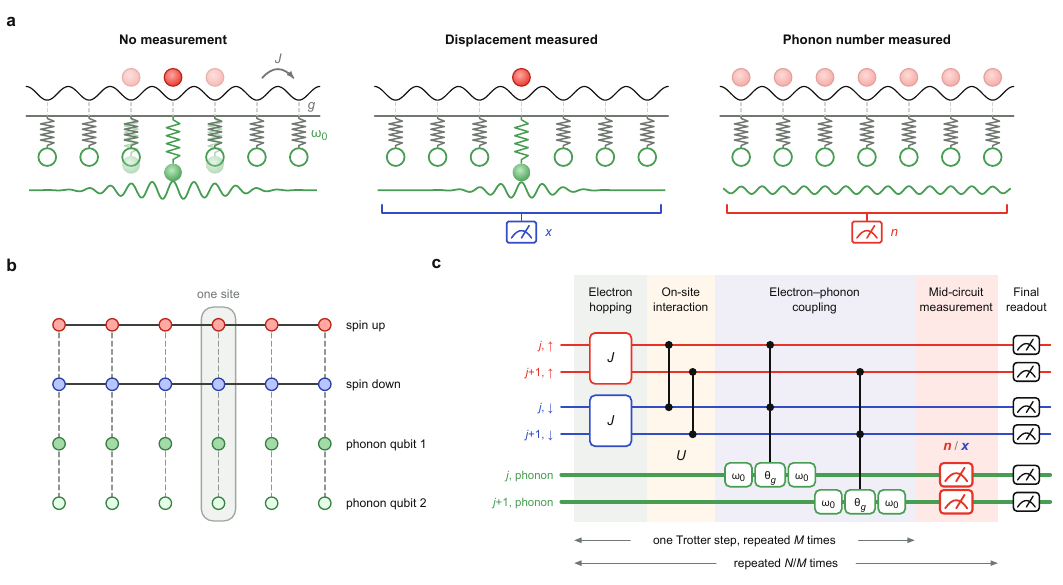}
\caption{\textbf{Hubbard--Holstein chain on a superconducting quantum processor.}
\textbf{a,} Polaron under monitoring in the Hubbard--Holstein chain. An electron (red) hops between neighboring sites. Without measurement (left) the electron is entangled with its phonon cloud. Measurements of the displacement (middle) pin the phonon displacement and keep the electron localized, whereas measurements of the phonon number (right) erase the record of the electron position and restore the electron mobility.
\textbf{b,} Qubit encoding. Each site maps onto a column of four qubits that encode the up-spin occupation, the down-spin occupation and the phonon number ($n\le3$). Solid and dashed lines denote the couplers used for the hopping and the on-site gates, respectively.
\textbf{c,} Monitored Trotterized circuit for two neighboring sites. In one Trotter step, the hopping between neighboring sites precedes the on-site kick, which comprises the interaction $U$, the electron--phonon gate $\theta_g$ and the phonon phase $\omega_0$. After every $M$ Trotter steps, all phonon qubits are measured (red shaded region) in either the $n$ or $x$ basis without reset.}
\label{fig1}
\end{figure*}
The interplay between electron--phonon coupling and strong electronic correlations underlies central problems in condensed-matter physics, including high-temperature superconductivity and the competition between Mott-insulating and charge-density-wave (CDW) orders~\cite{r1,frohlich,alexandrov,r2,r3,gruner,hirsch}. While conventional solid-state probes infer lattice coupling indirectly from electronic spectra, quantum simulators offer a controlled setting to resolve microscopic fermion--boson correlations~\cite{feynman,lloyd,georgescu}. Analog quantum simulators have explored electron--phonon models in few-site or single-carrier regimes~\cite{stojanovic12,mezzacapo,knorzer22,bruderer07,herrera13,hague12,mei13,stojanovic14,bhattacharya21,gorman18,lv18,valahu23,toyoda13,guo21,than26,r8,gajewski26}, and quantum gas microscopes have imaged static dressing clouds around mobile dopants in the occupation basis~\cite{koepsell19,ji21}. Yet observing and manipulating the real-time entanglement dynamics between interacting fermions and bosons has not been realized.

In this work, we report the observation of an entanglement-driven quantum Zeno effect of a polaron quasiparticle on a digital quantum simulator. The Hubbard--Holstein model is implemented on a superconducting processor by encoding the electrons and the local phonon modes in separate sets of qubits (Fig.~\ref{fig1}b). From the simultaneous measurement of the electrons and the phonons, we observe the formation of a polaron quasiparticle, characterized by a phonon cloud co-moving with the electron. The phonon-induced decoherence of the electron, quantified by the growth of the electron--phonon entanglement, suppresses the quasiparticle mobility through the quantum Zeno effect~\cite{misra,itano}. Remarkably, additional mid-circuit measurements of the phonon number can restore the coherence of the electron. These measurements establish entanglement-induced polaron mass enhancement, going beyond the semiclassical picture in which the electron is self-trapped by a static lattice potential.

Extending the experiments to half filling, we uncover a dynamical crossover between the Mott insulator and CDW order by measuring the nonequilibrium melting of charge- and spin-ordered states. Across this crossover, the dynamical stability of spin and charge correlations resolves the competition between on-site repulsion and phonon-mediated attraction. Resolving the CDW correlations in each phonon-number sector reveals how phonon excitations drive local electron pairing. Mid-circuit phonon-number measurements erase the staggered lattice displacement and melt the CDW order, pinpointing the entanglement-driven origin of the collective charge order. This measurement-controlled protocol establishes a general framework for probing and controlling competing orders in coupled fermion--boson systems.

\subsection*{Hubbard--Holstein circuit on a digital quantum processor}
\begin{figure*}[t]\centering
\includegraphics[width=\textwidth]{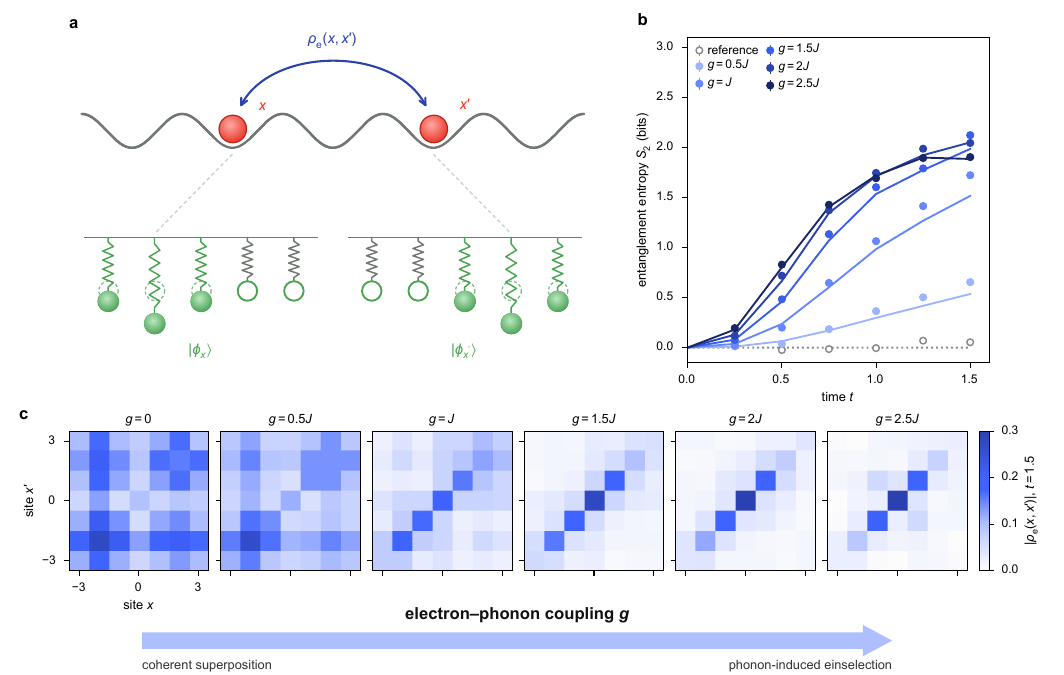}
\caption{\textbf{Phonon-induced decoherence and electron--phonon entanglement.}
\textbf{a,} Schematic of phonon-induced decoherence. The phonon state $|\phi_x\rangle$ depends on the electron position $x$. Finite coupling renders the phonon states at two positions distinguishable, suppressing the spatial coherence $\rho_\mathrm{e}(x,x')$ by their overlap $\langle\phi_{x'}|\phi_x\rangle$.
\textbf{b,} Second R\'enyi entanglement entropy $S_2$ between the electron and the phonons as a function of time. Increasing the coupling $g$ leads to faster growth of entanglement. Open gray circles denote the reference circuit without coupling.
\textbf{c,} Magnitude of the measured electron density matrix $|\rho_\mathrm{e}(x,x')|$ at $t=1.5$, illustrating the suppression of off-diagonal spatial coherence as $g$ increases.
Points denote the device data, whereas lines show the exact result of the same circuit. Error bars represent bootstrap standard deviations.}
\label{figent}
\end{figure*}
The Hubbard--Holstein model describes itinerant electrons with an on-site Coulomb repulsion that couple to localized phonon modes~\cite{r4,tezuka,fehske,hohenadler,r5}. We study the one-dimensional model on a chain of $L$ sites (Fig.~\ref{fig1}a), described by the Hamiltonian
\begin{equation}
\begin{aligned}H={}&-J\sum_{j,\sigma}\big(c^\dagger_{j\sigma}c_{j+1,\sigma}+\mathrm{h.c.}\big)+U\sum_j n_{j\uparrow}n_{j\downarrow}\\&+\omega_0\sum_j b^\dagger_jb_j+g\sum_j(n_j-n_\mathrm{eq})\big(b_j+b^\dagger_j\big).\end{aligned}
\label{eq:H}
\end{equation}
Here $J$, $U$, $\omega_0$ and $g$ denote the hopping amplitude, the on-site repulsion, the phonon frequency and the electron--phonon coupling, respectively. Throughout this work, energies are given in units of $J$, whereas the time $t$ is given in units of $\hbar/J$. The operator $c_{j\sigma}$ ($b_j$) annihilates an electron with spin $\sigma$ (a phonon) on site $j$. The electron number and the phonon number of site $j$ are given by $n_j=n_{j\uparrow}+n_{j\downarrow}$ and $\nph(j)=b_j^\dagger b_j$, respectively. Here $n_\mathrm{eq}$ denotes the reference density of electrons, at which the phonon mode is undisplaced. We set $n_\mathrm{eq}=0$ for the single-electron experiments and $n_\mathrm{eq}=1$ at half filling.

To realize the Hubbard--Holstein model on a digital quantum processor, we encode the fermionic modes by the Jordan--Wigner transformation~\cite{jw} onto two adjacent lines of $L$ qubits. The occupation of site $j$ with spin $\sigma$ is represented by qubit $j$ of the spin-$\sigma$ line (Fig.~\ref{fig1}b). The phonon mode of each site is encoded in binary in $N_\mathrm{q}$ additional qubits~\cite{macridin,sawaya}, which restricts the phonon number to $\nph\le2^{N_\mathrm{q}}-1$. For example, for $N_\mathrm{q}=2$ the qubits $q_0$ and $q_1$ encode $\nph=q_0+2q_1$. The phonon numbers $\nph=0$, 1, 2 and 3 are thereby represented by the two-qubit states $|q_1q_0\rangle=|00\rangle$, $|01\rangle$, $|10\rangle$ and $|11\rangle$, respectively. We use $N_\mathrm{q}=2$ unless explicitly stated otherwise. 

We Trotterize the time evolution into a periodic sequence of three unitary layers, $U_F=U_\mathrm{onsite}\,U_\mathrm{odd}\,U_\mathrm{even}$. The first and second layers, $U_\mathrm{even}$ and $U_\mathrm{odd}$, implement the hopping in a brick-wall pattern on the even and odd bonds, whereas the third layer, $U_\mathrm{onsite}$, implements the on-site terms containing $U$, $\omega_0$ and $g$. The circuit is executed on the superconducting processor \dev{} with the time step $\Delta t=0.25$ and $\omega_0=J$. In addition, we implement separate circuits with mid-circuit phonon readouts inserted after every $M$ applications of $U_F$, which enables controllable monitoring of the phonon dynamics during the time evolution~\cite{lichenfisher,skinner,noel,koh,hoke}. Finally, we employ symmetry-based postselection~\cite{bonet}, calibration with a reference circuit and zero-noise extrapolation~\cite{temme,li,giurgica} for error mitigation. The details are given in Supplementary Sections~\ref{sec:S1} and~\ref{sec:S3}.

\subsection*{Electron--phonon entanglement dynamics}
\begin{figure*}[t]\centering
\includegraphics[width=\textwidth]{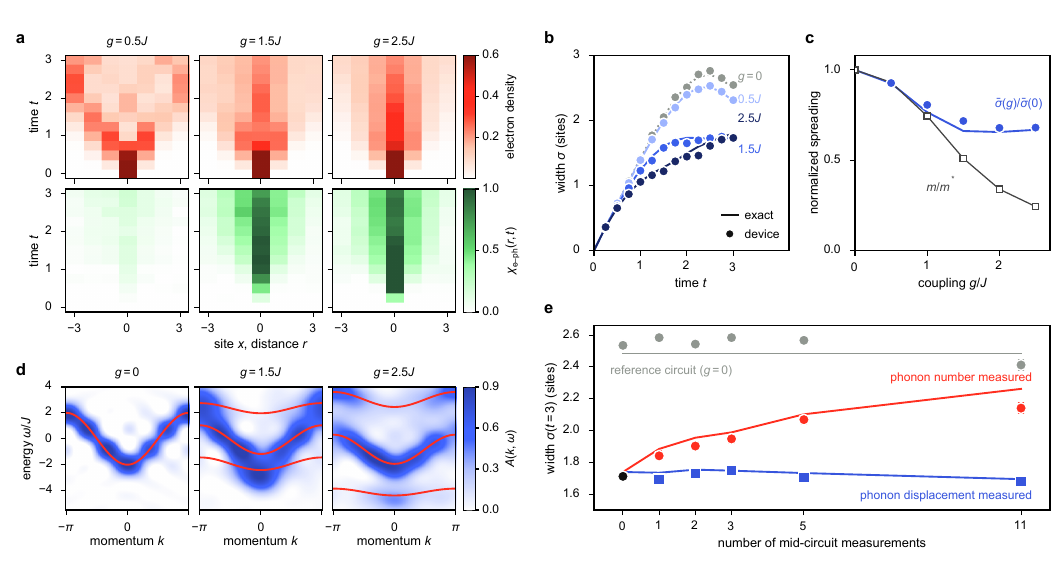}
\caption{\textbf{Entanglement-driven polaron slowing and measurement-induced recovery.}
\textbf{a,} Measured electron density $n_\mathrm{e}(x,t)$ (top) and electron--phonon density correlation $\chiep(r,t)$ at distance $r$ from the electron (bottom), showing the co-moving phonon cloud and suppressed spreading at larger $g$.
\textbf{b,} Spreading width $\sigma(t)$ compared with the uncoupled exact result (dotted line).
\textbf{c,} Late-time-averaged normalized spreading width $\bar\sigma(g)/\bar\sigma(0)$ alongside the inverse effective mass $m/m^*$ of an infinite chain (open squares), capturing polaron mass enhancement.
\textbf{d,} Single-particle spectral function $A(k,\omega)$ showing bandwidth narrowing and Franck--Condon sub-bands, overlaid with the free-electron and strong-coupling dispersions (red lines; Supplementary Section~\ref{sec:refcalc}).
\textbf{e,} Spreading width $\sigma(t=3)$ at $g=1.5J$ versus the number of mid-circuit measurements of the phonon number (red circles) and displacement (blue squares), where Fock-state projections restore spreading toward the uncoupled value (black circle shows the unmeasured circuit). Gray circles show the reference circuit ($g=10^{-3}J$) with phonon-number measurements.
Points denote device data, lines show exact circuit simulations, and error bars represent bootstrap standard deviations.}
\label{fig2}
\end{figure*}
We initialize a single spin-up electron at the central site of an $L=7$ chain with all phonon modes in the vacuum state. During the time evolution, we reconstruct the reduced density matrix of the electron, $\rho_\mathrm{e}(x,x')$, via quantum state tomography~\cite{james} (Methods and Extended Data Fig.~\ref{ed3}). Figure~\ref{figent}b shows the obtained second R\'enyi entanglement entropy, $S_2=-\log_2\mathrm{Tr}\,\rho_\mathrm{e}^2$~\cite{islam,brydges}. In the uncoupled reference circuit ($g=10^{-3}J$), $S_2$ remains within 0.07 bits of zero at all times, confirming that intrinsic device decoherence contributes negligibly to the measured entropy. On the other hand, at finite coupling, we observe that $S_2$ grows at a rate increasing with $g$ and saturates near two bits for $g\ge2J$, indicating that the phonons distinguish approximately four electron positions.

This entanglement growth manifests directly as a loss of spatial phase coherence in the reconstructed density matrices $\rho_\mathrm{e}$ (Fig.~\ref{figent}c). Without coupling, pronounced off-diagonal elements reflect a coherent superposition of the electron over the sites. Increasing $g$ suppresses these off-diagonal coherences until only the diagonal populations remain for $g\ge1.5J$. The phonons thus act as an internal environment that selects the position basis of the electron, a phenomenon termed phonon-induced einselection in analogy with environment-induced superselection~\cite{zurek}.

Microscopically, phonon-induced einselection follows directly from the joint electron--phonon wavefunction, $|\Psi\rangle=\sum_x\sqrt{p_x}\,|x\rangle|\phi_x\rangle$, where $|\phi_x\rangle$ denotes the phonon state conditioned on the electron occupying site $x$ (Fig.~\ref{figent}a). Tracing out the phonons gives
\begin{equation}
\rho_\mathrm{e}(x,x')=\mathrm{Tr}_\mathrm{ph}\,|\Psi\rangle\langle\Psi|=\sqrt{p_xp_{x'}}\,\langle\phi_{x'}|\phi_x\rangle.
\label{eq:rho}
\end{equation}
At finite coupling, the electron displaces the local phonon mode at its instantaneous position, rendering the phonon configurations of different sites increasingly orthogonal ($|\langle\phi_{x'}|\phi_x\rangle|<1$ for $x\neq x'$) and attenuating the off-diagonal spatial coherences $\rho_\mathrm{e}(x,x')$. The decreasing overlap $\langle\phi_{x'}|\phi_x\rangle$ thereby suppresses coherent hopping between sites, providing the microscopic mechanism of the quantum Zeno effect that slows down the polaron.

\subsection*{Decoherence-induced slowing of the polaron}
\begin{figure*}[t]\centering
\includegraphics[width=\textwidth]{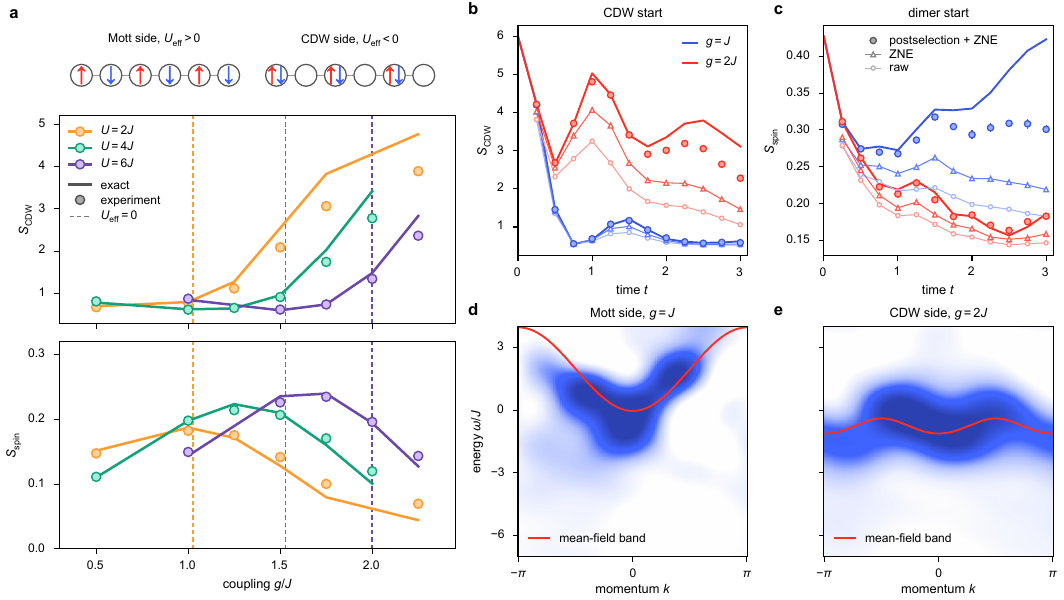}
\caption{\textbf{Dynamical Mott--CDW crossover and spectral reorganization at half filling.}
\textbf{a,} Charge structure factor $S_\mathrm{CDW}$ (top) and spin structure factor $S_\mathrm{spin}$ (bottom) for the CDW initial state versus coupling $g$ across different values of $U$, revealing a sharp crossover that tracks the sign reversal of the effective interaction ($\ue=0$, dashed lines).
\textbf{b,} Time evolution of $S_\mathrm{CDW}$ from the CDW initial state, showing enhanced CDW persistence at stronger coupling $g$.
\textbf{c,} Time evolution of $S_\mathrm{spin}$ from the singlet-dimer initial state, showing the suppression of spin correlations as $g$ increases.
\textbf{d, e,} Hole spectral function $A(k,\omega)$ on the Mott side (\textbf{d}) and on the CDW side (\textbf{e}), showing the reorganization of quasiparticle dispersion across the crossover. Red lines show the corresponding mean-field dispersions: a uniformly shifted free-electron band in the Mott regime (\textbf{d}) and the folded band of an electron in a staggered CDW background (\textbf{e}) (Supplementary Section~\ref{sec:refcalc}).
In \textbf{a}--\textbf{c}, filled circles denote device data after symmetry postselection and zero-noise extrapolation, whereas lines show exact circuit simulations. Open triangles and open circles denote data with zero-noise extrapolation only and raw data, respectively.}
\label{fig3}
\end{figure*}
\begin{figure*}[t]\centering
\includegraphics[width=\textwidth]{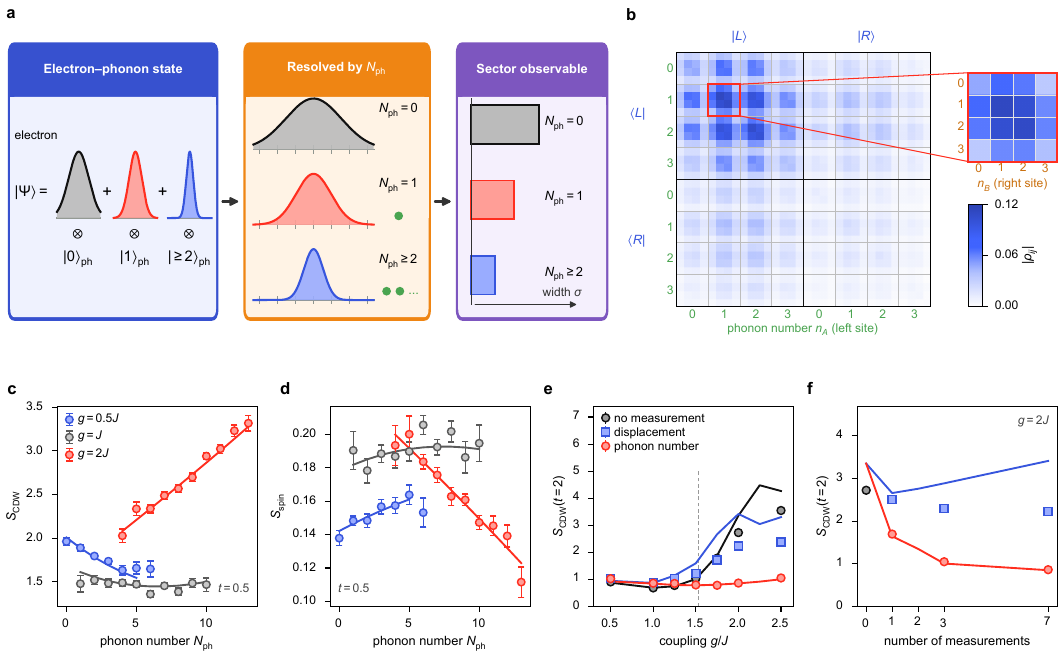}
\caption{\textbf{Phonon-resolved and measurement-controlled charge-density-wave correlations.}
\textbf{a,} Schematic of phonon-number resolution, where experimental shots are projected onto sectors of fixed total phonon number $N_\mathrm{ph}$ to extract sector-resolved electronic observables.
\textbf{b,} Magnitude of the reduced density matrix elements $|\rho|$ for an electron and phonons across two neighboring sites ($|L\rangle$, $|R\rangle$), reconstructed via quantum state tomography for the CDW initial state at $g=2J$ and $t=0.5$ (ordered by local phonon numbers $n_A$, $n_B$; Supplementary Fig.~\ref{figS:rho1}).
\textbf{c, d,} Sector-resolved charge structure factor $S_\mathrm{CDW}$ (\textbf{c}) and spin structure factor $S_\mathrm{spin}$ (\textbf{d}) versus $N_\mathrm{ph}$ at half filling, revealing enhanced CDW order in higher-phonon sectors alongside suppressed spin correlations.
\textbf{e,} Late-time $S_\mathrm{CDW}$ ($t=2$) versus coupling $g$ under phonon measurements after every Trotter step (dashed line marks $\ue=0$).
\textbf{f,} $S_\mathrm{CDW}$ ($t=2$) versus the number of mid-circuit measurements.
In \textbf{e} and \textbf{f}, measuring the phonon number (red circles) strongly suppresses CDW order compared with the unmeasured circuit (black circles), whereas measuring the phonon displacement (blue squares) preserves it. Points denote device data after postselection and zero-noise extrapolation, and lines show exact circuit simulations. Error bars represent bootstrap standard deviations (\textbf{c}, \textbf{d}) and extrapolation uncertainties (\textbf{e}, \textbf{f}).}
\label{figph}
\end{figure*}
Figure~\ref{fig2}a (top) shows the real-space evolution of the electron density $n_\mathrm{e}(x,t)=\langle n_{x\uparrow}\rangle$ relative to the central site. In contrast to the nearly ballistic spreading of the electron at weak coupling, increasing $g$ progressively localizes the wave packet near its origin, reducing the spreading width $\sigma(t)=[\sum_xx^2n_\mathrm{e}(x,t)/\sum_xn_\mathrm{e}(x,t)]^{1/2}$ (Fig.~\ref{fig2}b). Averaged over late times ($t=2.5$--3), the normalized spreading $\bar\sigma(g)/\bar\sigma(0)$ can be compared to the inverse effective mass $m/m^*$ up to $g\approx J$ before saturating at stronger coupling (Fig.~\ref{fig2}c and Supplementary Section~\ref{sec:refcalc.mass}). This saturation reflects the truncation of the phonon number to $n\le3$ per site, as confirmed by the additional experiment with three-qubit phonon encodings ($n\le7$) that recover stronger slowing at $g\ge1.5J$ (Extended Data Figs.~\ref{ed2} and~\ref{edn7}). The experiment thus captures polaron dynamics across the intermediate-coupling regime ($g\sim\omega_0$) preceding the strong-coupling Lang--Firsov limit~\cite{langfirsov}.

Simultaneous measurements of the electrons and phonons directly reveal the formation of a dressed polaron. The electron--phonon density correlation $\chiep(r,t)=\sum_x\langle n_\mathrm{e}(x)\,\nph(x+r)\rangle$ exhibits a sharp peak at $r=0$ that grows with $g$ and persists throughout the evolution, demonstrating a phonon cloud that co-moves with the electron (Fig.~\ref{fig2}a, bottom and Extended Data Fig.~\ref{ed1}). In momentum--energy space, the reconstructed single-particle spectral function $A(k,\omega)$ evolves from the single cosine band into a ladder of resonant sub-bands spaced by $\omega_0$ (Fig.~\ref{fig2}d and Methods). This splitting into Franck--Condon sub-bands, together with the downward polaron binding-energy shift (Extended Data Fig.~\ref{ed1}c), provides a hallmark spectral signature of the Holstein polaron~\cite{alexandrov,marijanovic26} and confirms the formation of a well-defined polaron quasiparticle.

To directly test the quantum Zeno mechanism underlying this polaron slowing, we perform mid-circuit measurements of the phonons after every $M$th Trotter step without resetting the qubits (Fig.~\ref{fig1}c and Methods). Depending on the measurement basis, measuring the phonon displacement leaves the spreading width at $t=3$ nearly unchanged, whereas measuring the phonon number restores the spreading monotonically toward the free-electron limit as the measurement frequency increases (Fig.~\ref{fig2}e). This basis-dependent delocalization arises because projecting the phonons onto Fock states erases the record of the electron position stored in the lattice displacement and removes the electron--phonon entanglement, acting as a quantum eraser~\cite{scully}. Unlike classical phonon physics, which is insensitive to the measured observable, this sensitivity to the measurement basis confirms the entanglement-driven origin of the polaron mass enhancement. Control experiments on the uncoupled reference circuit show that phonon readouts alone do not alter the electron spreading, ruling out hardware readout artifacts (Extended Data Fig.~\ref{edmid}).

\subsection*{Dynamical stability of the Mott and charge-density-wave correlations}
We next extend our protocol from a single polaron to half filling, where on-site Coulomb repulsion $U$ competes with phonon-mediated attraction. Focusing on the competition between antiferromagnetic Mott and CDW orders, we initialize an $L=6$ chain in either a staggered CDW state or a spin-singlet dimer state. We then track the staggered charge and spin structure factors, respectively,
\begin{equation}
\begin{aligned}S_\mathrm{CDW}&=\frac1L\Big\langle\Big(\sum_j(-1)^j(n_j-1)\Big)^2\Big\rangle,\\ S_\mathrm{spin}&=\frac1L\Big\langle\Big(\sum_j(-1)^j\frac{n_{j\uparrow}-n_{j\downarrow}}{2}\Big)^2\Big\rangle .\end{aligned}
\label{eq:sf}
\end{equation}
Varying the coupling $g$, the behavior of structure factors shows a sharp dynamical crossover between the Mott and CDW regimes at late times (Fig.~\ref{fig3}a). For the CDW initial state at $U=4J$, the time-averaged structure factors ($t=2$--3) show a steep rise in $S_\mathrm{CDW}$ accompanied by a drop in $S_\mathrm{spin}$ above $g\approx1.5J$, signaling the onset of CDW order. This crossover shifts monotonically to stronger coupling with increasing repulsion, from $g\approx1.2J$ at $U=2J$ to $g\approx1.9J$ at $U=6J$, closely tracking the sign reversal of the Lang--Firsov effective interaction $\ue=U-2g^2/\omega_0$~\cite{langfirsov,hirsch,r4,fehske,hohenadler} (dashed lines in Fig.~\ref{fig3}a). At $U=4J$, the observed dynamical crossover near $g\approx1.5J$ is consistent with the thermodynamic ground-state Mott--CDW phase boundary ($g\approx1.5$--$1.6J$) determined from density-matrix renormalization group (DMRG) simulations (Supplementary Section~\ref{sec:S6} and Supplementary Fig.~\ref{fig:dmrg}). Short-time quench dynamics from simple product states thus capture the equilibrium Mott--CDW phase boundary without requiring ground-state preparation.

Real-time trajectories at $U=4J$ highlight the contrasting stability of the two competing orders across this crossover (Fig.~\ref{fig3}b,c). Starting from the CDW state, $S_\mathrm{CDW}(t)$ rapidly decays within the first Trotter steps on the Mott side ($g=J$), whereas it rebounds and persists at late times on the CDW side ($g=2J$) (Fig.~\ref{fig3}b). Conversely, starting from the singlet-dimer state, the staggered spin correlations $S_\mathrm{spin}(t)$ recover and remain robust at $g=J$ but decay monotonically at $g=2J$ (Fig.~\ref{fig3}c).

The hole spectral function $A(k,\omega)$ directly resolves the accompanying change in the single-particle band structure across the crossover (Fig.~\ref{fig3}d,e). On the Mott side ($g=J$), the spectrum displays a single dispersive branch with the $2\pi$ periodicity of the uniform chain, consistent with the bare cosine band $-2J\cos k$. On the CDW side ($g=2J$), the periodicity halves to $\pi$, reflecting Brillouin-zone folding induced by the two-site unit cell of alternating electron pairs and lattice displacements. The measured dispersion matches the mean-field band of a hole moving through the staggered charge and phonon background (red lines in Fig.~\ref{fig3}d,e and Supplementary Section~\ref{sec:refcalc}). Disentangling how phonon excitations and staggered lattice displacements stabilize these bound electron pairs requires resolving the electronic correlations conditioned on the state of the lattice.

\subsection*{Charge-density-wave correlations controlled by measurements}
Sorting the shots by their total phonon number $N_\mathrm{ph}=\sum_j n_\mathrm{ph}(j)$ decomposes the electronic observables into individual phonon-number sectors (Fig.~\ref{figph}a). Figure~\ref{figph}c,d shows the phonon-number-resolved behavior of the CDW order at $t=0.5$. At strong coupling ($g=2J$), $S_\mathrm{CDW}$ increases monotonically with $N_\mathrm{ph}$ while $S_\mathrm{spin}$ decreases, whereas at weak coupling ($g=0.5J$) both trends reverse, with the crossover occurring near $g\approx1.1J$ (Extended Data Fig.~\ref{edph}b). This sign reversal reflects the energy balance of pair dissociation: when $\ue$ exceeds the vibrational energy left in the two displaced phonon modes, breaking an on-site pair releases excess energy into phonon excitations, whereas otherwise, dissociating a pair lowers the phonon number, concentrating intact pairs in high-$N_\mathrm{ph}$ sectors (Supplementary Section~\ref{sec:refcalc.3}).

Mid-circuit measurements of the phonons on the CDW initial state establish direct control over this many-body order (Fig.~\ref{figph}e,f and Methods). Projecting the phonons onto the displacement basis after every Trotter step largely preserves $S_\mathrm{CDW}$ across all couplings, whereas projecting onto the phonon-number basis melts the CDW correlations down to their weak-coupling baseline (Fig.~\ref{figph}e). Even a single mid-circuit readout of the phonon number substantially suppresses $S_\mathrm{CDW}$, and additional measurements erode the order progressively (Fig.~\ref{figph}f).

Quantum state tomography of an electron and the phonons on two neighboring sites exposes the microscopic origin of this basis-dependent melting (Fig.~\ref{figph}b). In the CDW state at $g=2J$ and $t=0.5$, the phonon vacuum is nearly depleted and spectral weight concentrates at finite phonon occupations on both sites, capturing the staggered lattice displacement and finite electron--phonon entanglement (Supplementary Figs.~\ref{figS:rho1}--\ref{figS:rho3}). Because this staggered lattice displacement binds the electron pairs to alternating sites, projecting the phonons onto Fock states erases the lattice displacement and releases the pairs, melting the CDW order. Selective readout of the lattice thus provides a direct handle to steer competing many-body orders.

\subsection*{Discussion}
We have observed the many-body dynamics of a monitored Hubbard--Holstein model on a digital quantum processor. Beyond this specific model, basis-selective monitoring provides a versatile diagnostic and control tool for strongly correlated quantum matter. Mid-circuit monitoring of the bosonic degrees of freedom isolates the role of fermion--boson entanglement and provides direct control over competing many-body phases.

Extending these circuits to two-dimensional lattices will allow exploration of bipolaron formation and phonon-mediated superconductivity. More broadly, the ability to monitor and manipulate fermion--boson entanglement directly applies to a wide class of hybrid quantum systems, such as electrons coupled to magnons, cavity photons or dynamical gauge fields. This capability opens a pathway to engineering nonequilibrium phases of quantum matter through measurement.

\par\vspace{4pt}
\renewcommand{\normalsize}{\normalsizeM}\normalsize
\section*{Methods}
\textbf{Circuit implementation.} The phonon mode of each site is encoded in two qubits $q_0$ and $q_1$ with $n=q_0+2q_1$, so that $n\le3$. A fixed two-qubit unitary $V$ diagonalizes the displacement $\hat x=b+b^\dagger$ in this space,
\begin{equation}
V\hat x\,V^\dagger=a\,Z_0+b\,Z_1,\label{eq:Vmain}
\end{equation}
where $Z_0$ and $Z_1$ are Pauli $Z$ operators on $q_0$ and $q_1$. The constants $a$ and $b$ and the matrix $V$ are given in Supplementary Section~\ref{sec:S1}.

We decompose the time evolution into Trotter steps, each of which consists of three layers of sequential unitary operations,
\begin{equation}
U_F=U_\mathrm{onsite}\,U_\mathrm{odd}\,U_\mathrm{even}.
\end{equation}
The hopping layers $U_\mathrm{even}$ and $U_\mathrm{odd}$ apply $\exp[i(J\,\Delta t/2)\allowbreak({XX+YY})]$ to neighboring qubits of the same spin line in a brick-wall pattern, alternating between the even and the odd bonds. The on-site layer is given by
\begin{equation}
\begin{split}
U_\mathrm{onsite}=\prod_j{}&e^{-i\omega_0\Delta t\,\nph(j)/2}\,e^{-i\Delta t[Un_{j\uparrow}n_{j\downarrow}+g\,(n_j-n_\mathrm{eq})\,\hat x_j]}\\
&\times e^{-i\omega_0\Delta t\,\nph(j)/2},
\end{split}
\end{equation}
where $\hat x_j=b_j+b^\dagger_j$ denotes the phonon displacement. With Eq.~(\ref{eq:Vmain}) the electron--phonon factor consists of two $Z$ rotations of the phonon qubits controlled by the site charge, applied between $V$ and $V^\dagger$. Before measurement the phonon qubits are returned to the Fock basis, so that every bit string yields the phonon number of each site.

\textbf{Observables.} The circuit that measures the Green function prepares the source site $x_0$ in an equal superposition of the initial state and the state with one electron added (single electron) or removed (half filling). The expectation values of $X$ and $Y$ on site $x$, including the Jordan--Wigner string where required, yield
\begin{equation}
G(x,t)=\langle X_x\rangle+i\langle Y_x\rangle .
\end{equation}
For a single electron the string is trivial, so two circuits per time step suffice. At half filling an up-spin electron is removed from site $x_0=2$, and the Green function is measured up to $t=3$, which yields the hole spectral function. The spectral function is defined from the Green function $G(x,t)=\langle c_{x\uparrow}(t)\,c^\dagger_{x_0\uparrow}(0)\rangle$ as
\begin{equation}
A(k,\omega)=\frac{1}{\pi}\,\mathrm{Re}\int_0^{\infty}\mathrm{d}t\;e^{i\omega t}\sum_xe^{-ik(x-x_0)}G(x,t).
\label{eq:akw}
\end{equation}
With the measured times, Eq.~(\ref{eq:akw}) is evaluated as
\begin{equation}
\begin{gathered}A(k,\omega)=\frac{1}{\pi}\,\mathrm{Re}\sum_{t_m}\Delta t\,w(t_m)\,e^{i\omega t_m}\sum_xe^{-ik(x-x_0)}G(x,t_m),\\ w(t)=e^{-(0.6\,t)^2/2},\end{gathered}
\end{equation}
where $t_m=m\,\Delta t$ are the measured times. The term at $t=0$ carries the weight $1/2$. The Gaussian window $w(t)$ and the time window $t\le3$ set the energy resolution, which amounts to approximately $J$, so that the polaron pole is not separated from the phonon sidebands spaced by $\omega_0$.

\textbf{Mid-circuit measurements.} The phonon qubits of all sites are measured without reset after every $M$th Trotter step except the last one. For the measurement of the phonon number the readout is inserted between $V^\dagger$ and the following $V$, where the phonon qubits are in the Fock basis. For the measurement of the displacement the readout is inserted between $V$ and $V^\dagger$, where by Eq.~(\ref{eq:Vmain}) the phonon qubits are in the eigenbasis of $\hat x$. Neither measurement requires additional two-qubit gates. During every readout, which lasts 1.14~$\mu$s, an XY4 sequence~\cite{viola} is applied to the qubits that are not measured, whereas no dynamical decoupling is applied outside the readout windows. Zero-noise extrapolation is performed by folding Trotter steps, whereas the measurement layers are not folded. The exact values are obtained from quantum-trajectory simulations of the same circuit with ideal projective measurements.

\textbf{Data analysis.} For error mitigation we apply symmetry-based postselection. Every gate conserves the total numbers of up-spin and down-spin electrons, $N_\uparrow$ and $N_\downarrow$, so we discard every shot whose final measurement yields values of $N_\uparrow$ or $N_\downarrow$ that differ from those of the initial state (Supplementary Section~\ref{sec:S3.2}). In the circuits with mid-circuit measurements, the postselection is applied only to the final measurement. The outcomes of the mid-circuit measurements are not used, so that every observable corresponds to the average over all measurement records. For zero-noise extrapolation (ZNE) we executed, in addition to every circuit without folding, five folded circuits with different randomly chosen Trotter steps for each of the noise scales $\lambda=1.5$ and 2. For the phonon-number-resolved analysis, every shot retained after the postselection is assigned to a phonon-number sector by its total phonon number $N_\mathrm{ph}=\sum_j\nph(j)$. Since $N_\mathrm{ph}$ is not conserved by the circuit, a phonon-number sector denotes the set of shots with a given outcome of the final measurement rather than a symmetry sector. All quantities evaluated within the sectors are therefore conditional averages.

\textbf{Statistics.} Error bars are obtained from a bootstrap at the level of individual shots. The number of shots per circuit of each experiment is listed in Supplementary Table~\ref{tab:shots}. For every circuit the measured counts are resampled from a multinomial distribution with the same number of shots. Each of 30 replicas (200 replicas for the data at $U=2J$ and $U=6J$ and for the mid-circuit measurements) is processed by the same analysis, with the error bar given by the standard deviation over the replicas.

\section*{Data availability}
The data that support the findings of this study are available from the corresponding authors upon reasonable request.

\section*{Code availability}
The code used to generate the circuits and to analyze the data is available from the corresponding authors upon reasonable request.

\begingroup\sffamily\fontsize{6}{7.5}\selectfont\renewcommand{\normalsize}{\sffamily\fontsize{6}{7.5}\selectfont}\setlength{\itemsep}{0pt}\setlength{\parsep}{0pt}

\endgroup

\section*{Acknowledgements}
We acknowledge the use of IBM Quantum services for this work. The views expressed are those of the authors and do not reflect the official policy or position of IBM or the IBM Quantum team. We acknowledge support from the National Research Foundation of Korea (NRF) funded by the Korean government (MSIT) (grant nos.~RS-2025-16070482, RS-2025-25464760, RS-2026-25607155, RS-2025-03392969, RS-2025-25446099 and RS-2023-NR119928) and from the Institute of Information \& Communications Technology Planning \& Evaluation (IITP) funded by the Korean government (MSIT) (grant no.~RS-2026-25519864).

\section*{Author contributions}
C.B.B. and Y. Koo performed the experiments and analyzed the data. K.J.A., Y.H., S.C. and Y. Kim wrote the manuscript and contributed to the discussion. M.J.P. wrote the manuscript, performed the experiments, analyzed the data and contributed to the discussion.

\section*{Competing interests}
The authors declare no competing interests.

\section*{Additional information}
Supplementary Information is available for this paper. Correspondence and requests for materials should be addressed to M.J.P.

\clearpage
\clearpage\onecolumn\restoregeometry
\renewcommand{\normalsize}{\normalsizeOne}\linespread{1.3}\normalsize\setlength{\parskip}{3pt}\captionsetup{font=small}
\renewcommand{\figurename}{Extended Data Fig.}
\setcounter{figure}{0}
\begin{figure}[h]\centering
\includegraphics[width=\textwidth]{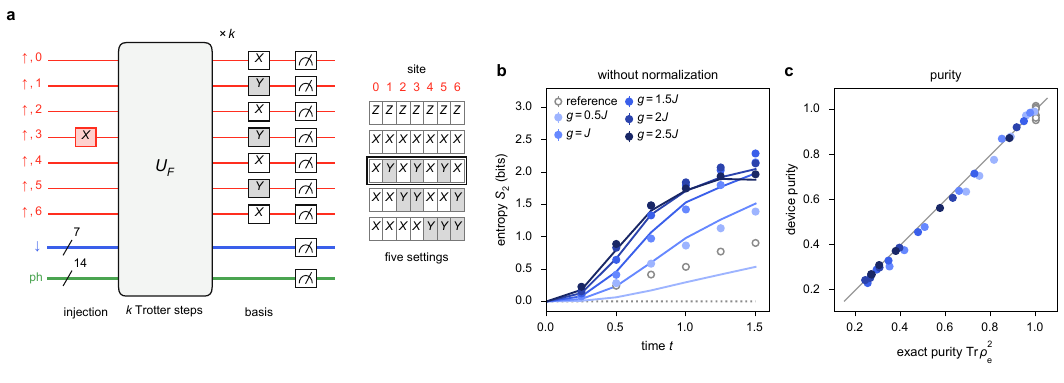}
\caption{\textbf{Tomography of the single-electron reduced density matrix.}
\textbf{a,} Measurement circuit. An up-spin electron is injected at the central site ($i=3$). After $k$ Trotter steps, each up-spin qubit is rotated into the $X$ or $Y$ basis and all 28 qubits are measured (with down-spin and phonon qubits measured in the $Z$ basis). The table lists the five up-spin measurement settings required to reconstruct $\rho_\mathrm{e}$. The framed row corresponds to the circuit shown.
\textbf{b,} Unnormalized second R\'enyi entropy $S_2$ (symbols and lines as in Fig.~\ref{figent}b). Whereas Fig.~\ref{figent}b normalizes the off-diagonal elements of $\rho_\mathrm{e}$ by the measured one-electron sector weight to mitigate particle-loss errors, the raw data shown here preserve the clear $g$-dependent entropy growth, confirming that it is not an artifact of normalization.
\textbf{c,} Measured state purity $\mathrm{Tr}\,\rho_\mathrm{e}^2$ compared against exact simulations across all couplings and times in Fig.~\ref{figent}b. The agreement demonstrates that particle-number postselection and normalization effectively suppress particle-loss errors.}
\label{ed3}
\end{figure}

\begin{figure}[h]\centering
\includegraphics[width=\textwidth]{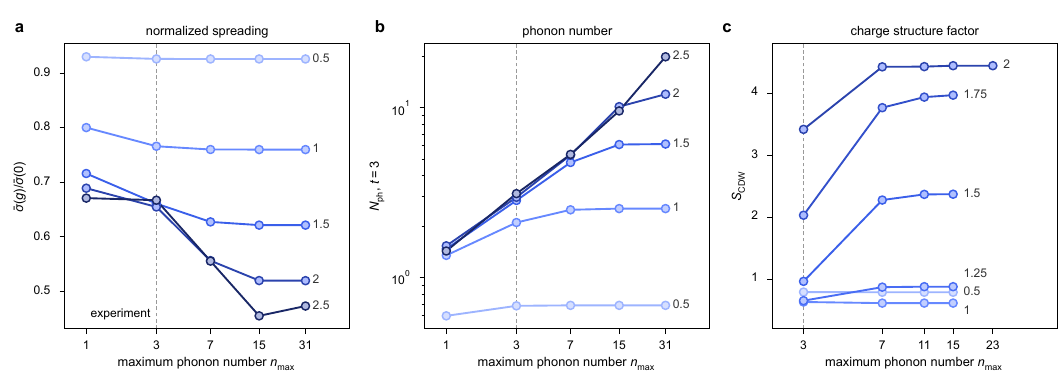}
\caption{\textbf{Convergence with phonon number truncation.} Matrix-product-state simulations of the circuits in Figs.~\ref{fig2} and \ref{fig3} as a function of the maximum phonon occupation $n_{\max}$ per site across the experimental couplings $g/J$ (Supplementary Section~\ref{sec:S4}). Vertical dashed lines mark the experimental truncation $n_{\max}=3$ (two phonon qubits per site, $N_\mathrm{q}=2$).
\textbf{a,} Normalized single-electron spreading $\bar{\sigma}(g)/\bar{\sigma}(0)$.
\textbf{b,} Total phonon number for a single electron.
\textbf{c,} Staggered charge structure factor $S_\mathrm{CDW}$ at half filling. All three observables already converge at $n_{\max}=3$ across the experimental coupling regime.}
\label{ed2}
\end{figure}

\begin{figure}[h]\centering
\includegraphics[width=\textwidth]{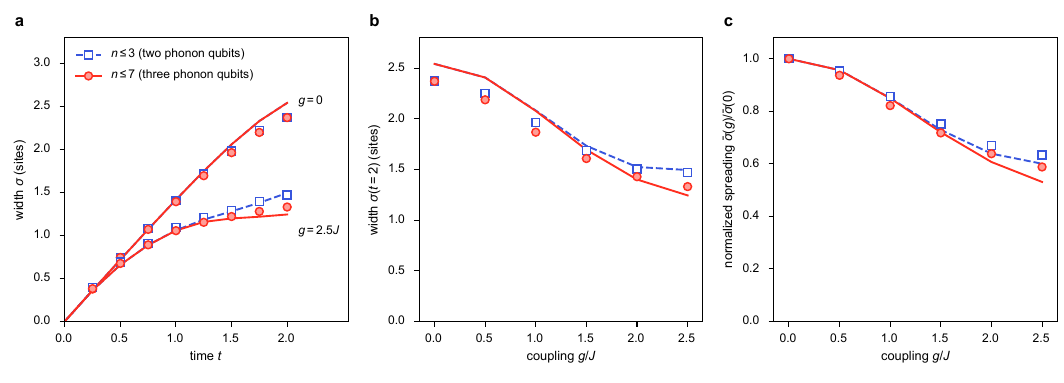}
\caption{\textbf{Single-electron spreading with three phonon qubits per site.} Hardware comparison on an $L=7$ chain using two ($n\le3$, blue squares, from Fig.~\ref{fig2}) versus three ($n\le7$, red circles) phonon qubits per site (\dev{}, electron-number postselected without zero-noise extrapolation). Dashed and solid lines show exact circuit simulations for $n\le3$ and $n\le7$, respectively.
\textbf{a,} Spreading width $\sigma(t)$ at $g=0$ and $g=2.5J$.
\textbf{b,} Spreading width $\sigma$ at $t=2$ as a function of coupling $g/J$.
\textbf{c,} Normalized spreading $\bar{\sigma}(g)/\bar{\sigma}(0)$, with $\bar{\sigma}$ the average of $\sigma(t)$ over $t=1.5$--2. The widths measured with the two truncations agree to within 0.14 sites at $t=2$ across all couplings, confirming that two phonon qubits per site suffice experimentally. The remaining deviations reflect the deeper circuit of the three-qubit encoding (Supplementary Section~\ref{sec:S4}).}
\label{edn7}
\end{figure}

\begin{figure}[h]\centering
\includegraphics[width=\textwidth]{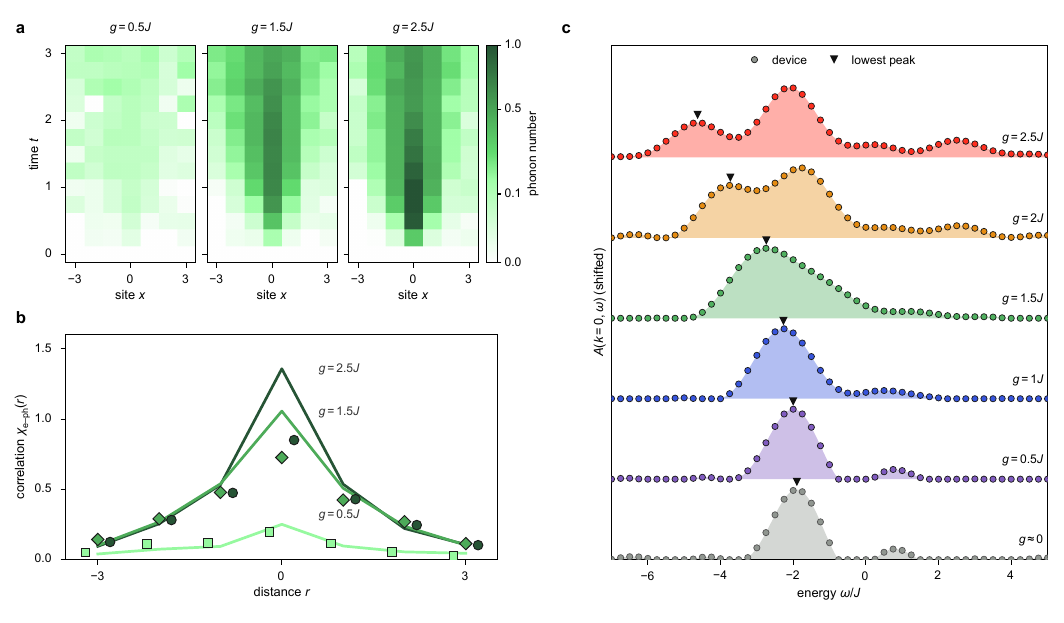}
\caption{\textbf{Phonon cloud and binding-energy shift of the polaron.} Measurements for a single electron on $L=7$ sites.
\textbf{a,} Time evolution of the local phonon number $\langle\nph(x)\rangle$ in the laboratory frame after subtracting the uncoupled reference circuit (plotted on a square-root color scale), showing suppressed phonon spreading and stronger local lattice displacement with increasing $g$.
\textbf{b,} Spatial profile of the phonon cloud $\chiep(r)$ at $t=3$ across different coupling strengths, demonstrating tighter localization around the electron at larger $g$. Points denote device data, and lines show exact circuit simulations. The points of the three couplings are offset horizontally for clarity.
\textbf{c,} Single-particle spectral function at zero momentum, $A(k=0,\omega)$, extracted from the measured Green function of Fig.~\ref{fig2}d (curves are vertically offset for clarity). Black triangles mark the lowest-energy peak.}
\label{ed1}
\end{figure}

\begin{figure}[h]\centering
\includegraphics[width=\textwidth]{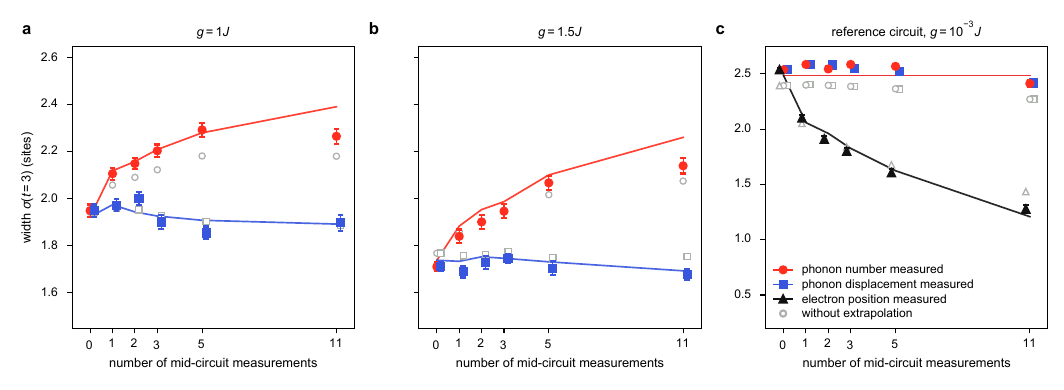}
\caption{\textbf{Mid-circuit measurements of the phonons and the electron.} Single-electron spreading width $\sigma$ at $t=3$ as a function of the number of mid-circuit measurements on \dev{} ($L=7$). Filled symbols show hardware data with electron-number postselection and zero-noise extrapolation, open gray symbols show postselected data without zero-noise extrapolation, and lines show exact simulations with ideal projective measurements.
\textbf{a, b,} Phonon-number (circles) and phonon-displacement (squares) measurements at $g=J$ (\textbf{a}) and $g=1.5J$ (\textbf{b}). Number measurements erase electron--phonon entanglement and restore the spreading toward the free-electron limit, whereas displacement measurements preserve the record of the electron position and leave the spreading width nearly unchanged.
\textbf{c,} Weakly coupled reference circuit ($g=10^{-3}J$). Repeated phonon readouts reduce the measured width by at most 0.12 sites, whereas direct mid-circuit measurements of the up-spin electron position (triangles) induce a conventional quantum Zeno slowdown.
Error bars represent bootstrap standard deviations.}
\label{edmid}
\end{figure}

\begin{figure}[h]\centering
\includegraphics[width=\textwidth]{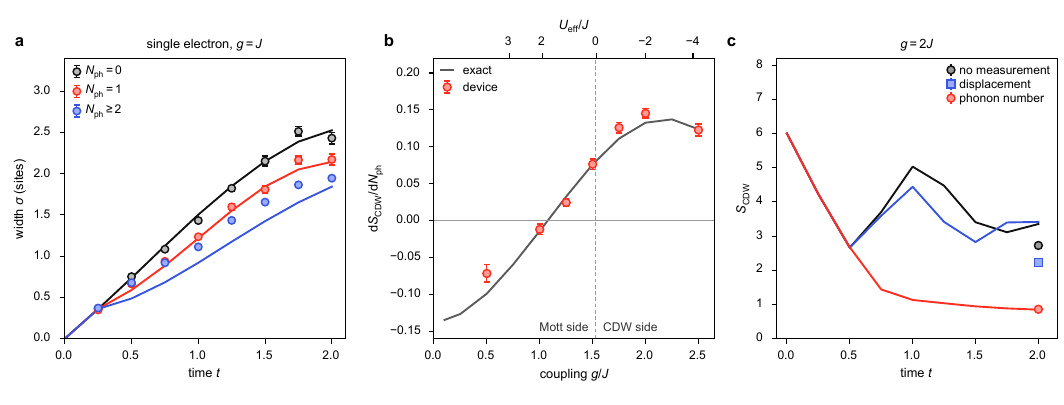}
\caption{\textbf{Phonon-number sectors and time dependence under monitoring.} Hardware measurements on \dev{}. Points show postselected and zero-noise-extrapolated data, and lines show exact circuit simulations.
\textbf{a,} Single-electron spreading width $\sigma(t)$ at $g=J$ ($L=7$) resolved by total phonon-number sector ($N_\mathrm{ph}=0$, $1$, and $\ge2$), showing a smaller spreading width in sectors with more phonons.
\textbf{b,} Regression slope $\mathrm{d}S_\mathrm{CDW}/\mathrm{d}N_\mathrm{ph}$ at $t=0.5$ versus coupling $g/J$ for the CDW initial state ($L=6$), reversing sign across the Mott--CDW crossover. The top axis shows the effective interaction $\ue=U-2g^2/\omega_0$, and the vertical dashed line marks $\ue=0$.
\textbf{c,} Time evolution of $S_\mathrm{CDW}(t)$ at $g=2J$ for the CDW initial state without mid-circuit measurement (black) and with phonon measurements after every Trotter step in the number (red) or displacement (blue) basis (hardware points at $t=2$), confirming that number readouts melt the CDW order while displacement readouts largely preserve it.
Error bars represent bootstrap standard deviations.}
\label{edph}
\end{figure}

\clearpage
\renewcommand{\figurename}{Fig.}

\setcounter{section}{0}
\renewcommand{\thesection}{S\arabic{section}}
\setcounter{figure}{0}
\renewcommand{\thefigure}{S\arabic{figure}}
\setcounter{equation}{0}
\renewcommand{\theequation}{S\arabic{equation}}
\raggedbottom
\renewcommand{\topfraction}{0.9}\renewcommand{\bottomfraction}{0.8}\renewcommand{\textfraction}{0.08}\renewcommand{\floatpagefraction}{0.85}
\setcounter{topnumber}{3}\setcounter{bottomnumber}{2}\setcounter{totalnumber}{4}
\setlength{\textfloatsep}{16pt plus 2pt minus 2pt}\setlength{\intextsep}{14pt plus 2pt minus 2pt}\setlength{\floatsep}{14pt plus 2pt minus 2pt}
\makeatletter\setlength{\@fptop}{0pt}\setlength{\@fpsep}{16pt}\makeatother
\captionsetup{skip=6pt}

\begin{center}
{\Large\bfseries Supplementary Material}\\[6pt]
{\large Polaron quantum Zeno effect and many-body entanglement dynamics\\ on a monitored Hubbard--Holstein quantum simulator}
\end{center}

\tableofcontents
\clearpage

\section{Hubbard--Holstein model}
\label{sec:model}

\subsection{Hamiltonian}
\label{sec:model.1}
The Hubbard--Holstein model describes electrons on a lattice with an on-site repulsive interaction and a coupling to a local lattice vibration~\cite{r1,r4,r5}. On a chain of $L$ sites the Hamiltonian is given by
\begin{equation}
H=-J\sum_{j,\sigma}\big(c^\dagger_{j\sigma}c_{j+1,\sigma}+\mathrm{h.c.}\big)+U\sum_jn_{j\uparrow}n_{j\downarrow}+\omega_0\sum_jb_j^\dagger b_j+g\sum_j(n_j-n_\mathrm{eq})\big(b_j+b_j^\dagger\big).
\label{eq:HH}
\end{equation}
The first term is the hopping of electrons with spin $\sigma$ between neighboring sites with amplitude $J$. The second term is the Hubbard repulsion $U$ between two electrons on the same site. The third term describes one dispersionless phonon mode of frequency $\omega_0$ on every site. The fourth term is the electron--phonon coupling. The charge of site $j$, measured from the reference density of electrons $n_\mathrm{eq}$ as $n_j-n_\mathrm{eq}$, couples with strength $g$ to the displacement $\hat x_j=b_j+b_j^\dagger$ of the mode on the same site. At half filling we set $n_\mathrm{eq}=1$. A doubly occupied site and an empty site therefore push the lattice in opposite directions, whereas a singly occupied site does not couple to the lattice. For a single electron we set $n_\mathrm{eq}=0$, so that the empty chain has an undistorted lattice.

\subsection{Atomic limit and effective on-site interaction}
\label{sec:model.2}
Without hopping every site is independent. For a fixed charge $d=n_j-1$ the phonon mode of the site is governed by
\begin{equation}
h_d=\omega_0\,b^\dagger b+g\,d\,(b+b^\dagger)=\omega_0\Big(b^\dagger+\frac{gd}{\omega_0}\Big)\Big(b+\frac{gd}{\omega_0}\Big)-\frac{g^2d^2}{\omega_0}.
\end{equation}
This is a displaced oscillator. Its ground state is a coherent state with mean phonon number $\bar n=g^2d^2/\omega_0^2$ and energy $-\varepsilon_b d^2$, with the binding energy $\varepsilon_b=g^2/\omega_0$. The unitary that removes the coupling from the Hamiltonian in this limit is the Lang--Firsov transformation~\cite{s_lf}.

For a single electron the distorted site lowers the energy by $\varepsilon_b$. When the electron hops, the distortion must accompany it. The electron together with its phonon cloud is the polaron. For $\omega_0\gg J$ the hopping amplitude is reduced by the overlap of the displaced and the undisplaced oscillator ground states, $J\to J\,e^{-g^2/\omega_0^2}$. The polaron band is therefore narrow and the effective mass is large.

We now derive the effective on-site interaction $\ue=U-2g^2/\omega_0$ of the main text. We consider half filling, for which $n_\mathrm{eq}=1$. The Lang--Firsov transformation is generated by the anti-Hermitian operator
\begin{equation}
S=\frac{g}{\omega_0}\sum_j(n_j-1)\big(b_j^\dagger-b_j\big).
\end{equation}
With $[S,b_j]=-(g/\omega_0)(n_j-1)$ and $[S,c_{j\sigma}]=-(g/\omega_0)(b_j^\dagger-b_j)\,c_{j\sigma}$ the transformed operators are given by
\begin{equation}
e^{S}b_je^{-S}=b_j-\frac{g}{\omega_0}(n_j-1),\qquad e^{S}c_{j\sigma}e^{-S}=c_{j\sigma}X_j,\qquad X_j=e^{-(g/\omega_0)(b_j^\dagger-b_j)} .
\end{equation}
The electron number $n_j$ is unchanged. Inserting the transformed phonon operator into the third and fourth terms of Eq.~(\ref{eq:HH}) gives
\begin{equation}
\omega_0\,b_j^\dagger b_j+g\,(n_j-1)\big(b_j+b_j^\dagger\big)\;\longrightarrow\;\omega_0\,b_j^\dagger b_j-\frac{g^2}{\omega_0}(n_j-1)^2 .
\end{equation}
The coupling term is removed, and a term quadratic in the site charge remains. For fermions $n_{j\sigma}^2=n_{j\sigma}$, so that
\begin{equation}
(n_j-1)^2=1-n_j+2\,n_{j\uparrow}n_{j\downarrow} .
\end{equation}
The transformed Hamiltonian is therefore given by
\begin{equation}
e^{S}He^{-S}=-J\sum_{j,\sigma}\big(c^\dagger_{j\sigma}c_{j+1,\sigma}X_j^\dagger X_{j+1}+\mathrm{h.c.}\big)+\Big(U-\frac{2g^2}{\omega_0}\Big)\sum_jn_{j\uparrow}n_{j\downarrow}+\omega_0\sum_jb_j^\dagger b_j+\frac{g^2}{\omega_0}\sum_j(n_j-1) .
\end{equation}
The last term is a constant for a fixed electron number. The on-site interaction is replaced by
\begin{equation}
U_\mathrm{eff}=U-2\varepsilon_b=U-\frac{2g^2}{\omega_0}.
\label{eq:ueffS}
\end{equation}
This result is exact. The electron--phonon coupling now appears only in the hopping term through the operators $X_j^\dagger X_{j+1}$, which displace the phonon modes of the two sites when an electron hops. Without hopping Eq.~(\ref{eq:ueffS}) follows directly from the energies of the three charge states of a site. A singly occupied site has $d=0$ and energy zero. A doubly occupied site has $d=1$ and energy $U-\varepsilon_b$. An empty site has $d=-1$ and energy $-\varepsilon_b$. Moving one electron between two singly occupied sites creates one doubly occupied and one empty site, and the energy changes by $U-2\varepsilon_b$.

In the space $n\le3$ the operators $b$ and $b^\dagger$ no longer satisfy $[b,b^\dagger]=1$, and the transformation above is not exact. The energies of the three charge states remain well defined. The binding energy $\varepsilon_b$ is then minus the lowest eigenvalue of the $4\times4$ matrix
\begin{equation}
h_{\pm1}=\begin{pmatrix}0&\pm g&0&0\\ \pm g&\omega_0&\pm\sqrt2\,g&0\\ 0&\pm\sqrt2\,g&2\omega_0&\pm\sqrt3\,g\\ 0&0&\pm\sqrt3\,g&3\omega_0\end{pmatrix},
\end{equation}
and the expression for $\ue$ of the main text holds with this value. The two signs give the same spectrum. For $\omega_0=J$ we find $\varepsilon_b=0.25J$, $0.96J$, $1.93J$, $3.00J$ and $4.11J$ at $g/J=0.5$, 1, 1.5, 2 and 2.5. The unrestricted values $g^2/\omega_0$ are $0.25J$, $J$, $2.25J$, $4J$ and $6.25J$.

For $U_\mathrm{eff}>0$ singly occupied sites are favored, and the system is on the Mott side with antiferromagnetic spin correlations. For $U_\mathrm{eff}<0$ electrons form on-site pairs. With hopping the pairs order on every second site and form a charge-density wave. In one dimension a metallic phase has been found in a narrow region between the two~\cite{r4}. For $U=4J$ and $\omega_0=J$ the effective interaction vanishes at $g=\sqrt2\,J$.

\subsection{Phonon qubits and Trotterized time evolution}
\label{sec:model.3}
The experiment modifies the model of Eq.~(\ref{eq:HH}) in two ways. First, every phonon mode is encoded in two qubits, which restricts the phonon number to $n\le3$. In this four-dimensional space the displacement $\hat x$ has the eigenvalues $\pm(3\pm\sqrt6)^{1/2}$. The ground state of $h_d$ is no longer a coherent state, and the binding energy $\varepsilon_b$ is smaller than $g^2/\omega_0$. For $\omega_0=J$ the effective interaction $U_\mathrm{eff}=U-2\varepsilon_b$ of the model with $n\le3$ vanishes at $g\approx1.53J$ in place of $\sqrt2\,J$. The dependence of the results on the number of phonon qubits is examined in Section~\ref{sec:S4}.

Second, the time evolution is Trotterized into a periodic sequence of gates. One Trotter step of duration $\Delta t$ applies the hopping as two brick-wall layers on the even and the odd bonds, followed by the on-site terms. The unitary of one Trotter step is $U_F=U_\mathrm{onsite}\,U_\mathrm{odd}\,U_\mathrm{even}$ (Section~\ref{sec:S1.2}). It conserves $N_\uparrow$ and $N_\downarrow$ exactly, like Eq.~(\ref{eq:HH}). Energy is conserved only modulo $2\pi/\Delta t$. For $\Delta t=0.25$ the single-particle spectrum of the circuit agrees with that of Eq.~(\ref{eq:HH}) to within $0.06J$. The electron--phonon coupling enters as the angle $\theta_g=g\,\Delta t$ of a rotation of the phonon qubits that is controlled by the charge of the site.

\section{Qubit mapping and circuit implementation}
\label{sec:S1}

\subsection{Encoding of electrons and phonons}
\label{sec:S1.1}
The fermionic modes are mapped onto two lines of $L$ qubits by the Jordan--Wigner transformation~\cite{s1}. One line encodes the up-spin modes and the other line encodes the down-spin modes. The occupation $n_{j\uparrow}$ of site $j$ with spin up is represented by qubit $j$ of the up-spin line. The qubit states $|1\rangle$ and $|0\rangle$ correspond to the occupied and the empty site, respectively. The occupation $n_{j\downarrow}$ is represented in the same way by qubit $j$ of the down-spin line.

\begin{figure}[!htb]
\centering
\includegraphics[width=0.95\textwidth]{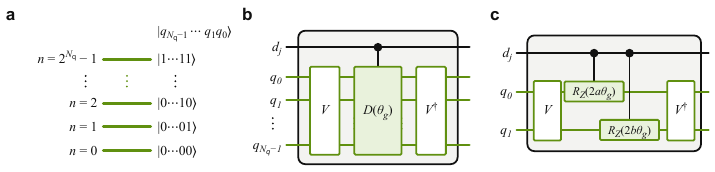}
\caption{\textbf{Encoding of the phonon mode and electron--phonon kick.} \textbf{a,} Binary encoding of the Fock levels $n=0,\dots,2^{N_\mathrm{q}}-1$ of one phonon mode in $N_\mathrm{q}$ qubits. \textbf{b,} Electron--phonon kick on site $j$. The unitary $V$ diagonalizes the displacement $\hat x$. The diagonal unitary $D(\theta_g)=\exp(-i\theta_gV\hat xV^\dagger)$ is applied with the exponent $d_j$, the charge of the site. The unitary $V^\dagger$ returns the phonon qubits to the Fock basis. \textbf{c,} Kick for $N_\mathrm{q}=2$, where $D(\theta_g)$ reduces to two $Z$ rotations [Eq.~(\ref{eq:V})].}
\label{fig:enc}
\end{figure}

Each site is assigned $N_\mathrm{q}$ phonon qubits $q_0,\dots,q_{N_\mathrm{q}-1}$, which are coupled to the electron qubits of the same site. The phonon number $n$ of the site is encoded in these qubits in binary,
\begin{equation}
n=\sum_{m=0}^{N_\mathrm{q}-1}2^m q_m ,
\label{eq:binary}
\end{equation}
so that the phonon number is restricted to $n\le 2^{N_\mathrm{q}}-1$. The experiments of this work use $N_\mathrm{q}=2$, which corresponds to $n\le3$ and $n=q_0+2q_1$ (Supplementary Fig.~\ref{fig:enc}a). The electron--phonon coupling contains the phonon displacement $\hat x=b+b^\dagger$, which is not diagonal in the binary Fock encoding~\cite{s_macridin,s_sawaya}. For any $N_\mathrm{q}$, $\hat x$ is diagonalized by a fixed unitary $V$ that acts on the phonon qubits of one site. For $N_\mathrm{q}=2$ this two-qubit unitary yields
\begin{equation}
V\hat x\,V^\dagger=a\,Z_0+b\,Z_1 ,
\label{eq:V}
\end{equation}
where $Z_0$ and $Z_1$ are Pauli $Z$ operators on $q_0$ and $q_1$. The constants $a$ and $b$ and the matrix $V$ follow from the spectrum of $\hat x$ in this space. In the Fock basis $|n\rangle$, $n=0,\dots,3$, $\hat x$ is the $4\times4$ tridiagonal matrix with entries $\langle n+1|\hat x|n\rangle=\sqrt{n+1}$. Its eigenvalues are $\pm\xi_+$ and $\pm\xi_-$, with $\xi_\pm=(3\pm\sqrt6)^{1/2}$. Equation~(\ref{eq:V}) holds with
\begin{equation}
a=\frac{\xi_++\xi_-}{2},\qquad b=\frac{\xi_+-\xi_-}{2}.
\end{equation}
The computational state $|j\rangle=|q_1q_0\rangle$, with $j=q_0+2q_1$, is assigned the displacement $x_j=a(-1)^{q_0}+b(-1)^{q_1}$. This gives $x_0=\xi_+$, $x_1=-\xi_-$, $x_2=\xi_-$ and $x_3=-\xi_+$. Row $j$ of $V$ is the normalized eigenvector of $\hat x$ with eigenvalue $x_j$, written in the Fock basis. These eigenvectors are the truncated Hermite functions,
\begin{equation}
\langle j|V|n\rangle=\frac{h_n(x_j)}{\|h(x_j)\|},\qquad h(x)=\Big(1,\;x,\;\frac{x^2-1}{\sqrt2},\;\frac{x(x^2-3)}{\sqrt6}\Big),
\label{eq:Vrows}
\end{equation}
where $\|h(x)\|$ is the Euclidean norm of the four-component vector $h(x)$. The sign of each row is a free choice.

The on-site electron--phonon evolution of one Trotter step is the unitary $\exp(-i\theta_g d_j\hat x)$ on site $j$. Here $\theta_g=g\,\Delta t$ is the coupling angle per Trotter step, and $d_j$ is the charge to which the phonon couples. It is given by $d_j=n_j-n_\mathrm{eq}$, with $n_j=n_{j\uparrow}+n_{j\downarrow}$. The reference density is $n_\mathrm{eq}=0$ in the circuits with a single electron and $n_\mathrm{eq}=1$ in the circuits at half filling. We refer to this unitary as the electron--phonon kick. With Eq.~(\ref{eq:V}) the kick becomes
\begin{equation}
e^{-i\theta_g d_j\hat x}=V^\dagger\,e^{-i\theta_g d_j(aZ_0+bZ_1)}\,V .
\end{equation}
The middle factor consists of two $Z$ rotations of the phonon qubits with angles $2a\theta_gd_j$ and $2b\theta_gd_j$. These rotations are controlled by the electron qubits of site $j$. They are applied between $V$ and $V^\dagger$ (Supplementary Fig.~\ref{fig:enc}b,c). The phonon energy $\omega_0n$ is diagonal in the Fock basis. Two consecutive kicks are therefore joined by $V^\dagger e^{-i\omega_0\Delta t\,n}V$ on the two phonon qubits of each site. Before the measurement the phonon qubits are rotated back to the Fock basis. A measurement in the computational basis then gives the phonon number $n$ of every site directly.

\subsection{Gate decomposition of the Trotter step}
\label{sec:S1.2}
We decompose the time evolution into Trotter steps, each of which consists of three layers of sequential unitary operations,
\begin{equation}
U_F=U_\mathrm{onsite}\,U_{\rm odd}\,U_{\rm even}
\end{equation}
(main-text Fig.~\ref{fig1}c). The first two layers apply the hopping in a brick-wall pattern on the even and the odd bonds,
\begin{equation}
U_{\rm even}=\prod_{\sigma=\uparrow,\downarrow}\;\prod_{j\ {\rm even}}e^{\,i\frac{J\,\Delta t}{2}\left(X_{j\sigma}X_{j+1,\sigma}+Y_{j\sigma}Y_{j+1,\sigma}\right)},\qquad
U_{\rm odd}=\prod_{\sigma=\uparrow,\downarrow}\;\prod_{j\ {\rm odd}}e^{\,i\frac{J\,\Delta t}{2}\left(X_{j\sigma}X_{j+1,\sigma}+Y_{j\sigma}Y_{j+1,\sigma}\right)} .
\end{equation}
Here $X_{j\sigma}$ and $Y_{j\sigma}$ are Pauli operators on qubit $j$ of the spin-$\sigma$ line. Under the Jordan--Wigner transformation $\tfrac12(X_{j\sigma}X_{j+1,\sigma}+Y_{j\sigma}Y_{j+1,\sigma})=c^\dagger_{j\sigma}c_{j+1,\sigma}+{\rm h.c.}$, so each factor equals $e^{-i\,\Delta t\,H_{{\rm hop},j}}$ with $H_{{\rm hop},j}=-J\,(c^\dagger_{j\sigma}c_{j+1,\sigma}+{\rm h.c.})$. The third layer applies the on-site terms on every site, including the phonon energy $\omega_0 n_{{\rm ph},j}$, the Hubbard interaction $U n_{j\uparrow}n_{j\downarrow}$ and the electron--phonon coupling $g\,d_j\,\hat x_j$. Its unitary is given by
\begin{equation}
U_\mathrm{onsite}=\prod_{j}\;e^{-i\frac{\omega_0\Delta t}{2}n_{{\rm ph},j}}\;e^{-i\,\Delta t\left[U\,n_{j\uparrow}n_{j\downarrow}+g\,d_j\,\hat x_j\right]}\;e^{-i\frac{\omega_0\Delta t}{2}n_{{\rm ph},j}} ,
\end{equation}
where $n_{{\rm ph},j}=b_j^\dagger b_j$ is the phonon number and $\hat x_j=b_j+b_j^\dagger$ the phonon displacement of site $j$. Both operators act on the two phonon qubits of site $j$. The three factors have the following meaning. The outer factors $e^{-i\omega_0\Delta t\,n_{{\rm ph},j}/2}$ advance the free oscillation of the phonon mode by half a time step each. Their effect is a phase $e^{-i\omega_0\Delta t\,n/2}$ on the Fock state $|n\rangle$, which is diagonal in the binary encoding of the phonon qubits. The middle factor contains the two interaction terms, which commute with each other. The term $U n_{j\uparrow}n_{j\downarrow}$ gives the phase $e^{-iU\Delta t}$ to a doubly occupied site and acts only on the two electron qubits of the site. The term $g\,d_j\,\hat x_j$ displaces the phonon mode by an amount proportional to the local charge $d_j$. The charge is $d_j=n_j$ in the circuits with a single electron of main-text Fig.~\ref{fig2} and $d_j=n_j-1$ in the circuits at half filling of main-text Fig.~\ref{fig3}. Splitting the phonon energy into two halves around the interaction term makes the Trotter step symmetric in time. Finally, Table~\ref{tab:cz} lists the two-qubit gate counts and durations of the transpiled device circuits. The number of CZ gates per Trotter step does not depend on the initial state or on the coupling $g$.

\begin{table}[!htb]
\centering
\footnotesize
\setlength{\tabcolsep}{5pt}
\begin{tabular}{lccccccc}
\hline
Run & $L$ & Qubits & \shortstack{CZ per\\step} & \shortstack{CZ per site\\and step} & \shortstack{CZ for state\\preparation} & \shortstack{CZ at\\$k=12$} & \shortstack{Duration at\\$k=12$ ($\mu$s)}\\
\hline
Fig.~\ref{fig2}, one electron & 7 & 28 & 108 & 15.4 & 0 & 1296 & 20.6\\
Fig.~\ref{fig3}, CDW & 6 & 24 & 92 & 15.3 & 6 & 1110 & 19.7\\
Fig.~\ref{fig3}, dimer & 6 & 24 & 92 & 15.3 & 75 & 1179 & 22.1\\
\hline
\end{tabular}
\caption{Two-qubit gate counts and durations of the transpiled circuits on ibm\_phoenix. $k$ is the number of Trotter steps. Every circuit is shorter than 15\% of the median $T_1$ of the device qubits, which is about $185~\mu$s.}
\label{tab:cz}
\end{table}

\subsection{Measurement of the spectral function}
\label{sec:S1.3}
The single-particle and hole spectral functions $A(k,\omega)$ shown in main-text Figs.~\ref{fig2}d and~\ref{fig3}d,e are obtained from the time-domain Green function $G(x,t)$ by a windowed Fourier transform (Methods). To measure $G(x,t)$ directly on the processor~\cite{s_somma}, the circuit initializes a source site $x_0$ in the equal superposition $(|\psi_0\rangle+|\psi_\pm\rangle)/\sqrt2$, where $|\psi_0\rangle$ is the reference state and $|\psi_\pm\rangle$ is the same state with one up-spin electron added to ($+$) or removed from ($-$) site $x_0$. In the single-electron experiments, this preparation reduces to a Hadamard gate on the up-spin qubit of the injection site.

After $k$ Trotter steps, the up-spin qubits are measured in the $X$ or $Y$ basis, yielding $G(x,t)=\langle X_x\rangle+i\langle Y_x\rangle$ at distance $x$ from the source. In the one-electron sector, no other electrons occupy the sites between $x_0$ and $x$, so that the Jordan--Wigner string reduces to the identity. Two circuits ($X$ and $Y$ bases) therefore suffice per time point. At half filling, an up-spin electron is removed from site $x_0=2$ and the Jordan--Wigner string $Z_0\cdots Z_{x-1}$ is evaluated directly from the measured bit strings. Since the circuits measure $X$ or $Y$ on one target site $x$ at a time, each time point requires $2L$ circuits. In addition to $G(x,t)$, the same $X$- and $Y$-basis bit strings in the one-electron sector yield the real part of the off-diagonal elements of the reduced density matrix $\mathrm{Re}\,\rho_\mathrm{e}(x,x')=\langle X_xX_{x'}\rangle=\langle Y_xY_{x'}\rangle$ for $x\neq x'$, while computational ($Z$-basis) readouts provide the joint site-resolved electron and phonon distributions.

\section{Error suppression and mitigation}
\label{sec:S3}

\subsection{Qubit layout selection}
\label{sec:S2}\label{sec:S2.1}
The experiments of this work were carried out in several runs on ibm\_phoenix. The runs with a single electron use a chain of $L=7$ sites with 28 qubits. The runs at half filling use a chain of $L=6$ sites with 24 qubits. Every device value is compared with the exact, noiseless result of the same circuit.

\begin{figure}[!htb]
\centering
\includegraphics[width=0.95\textwidth]{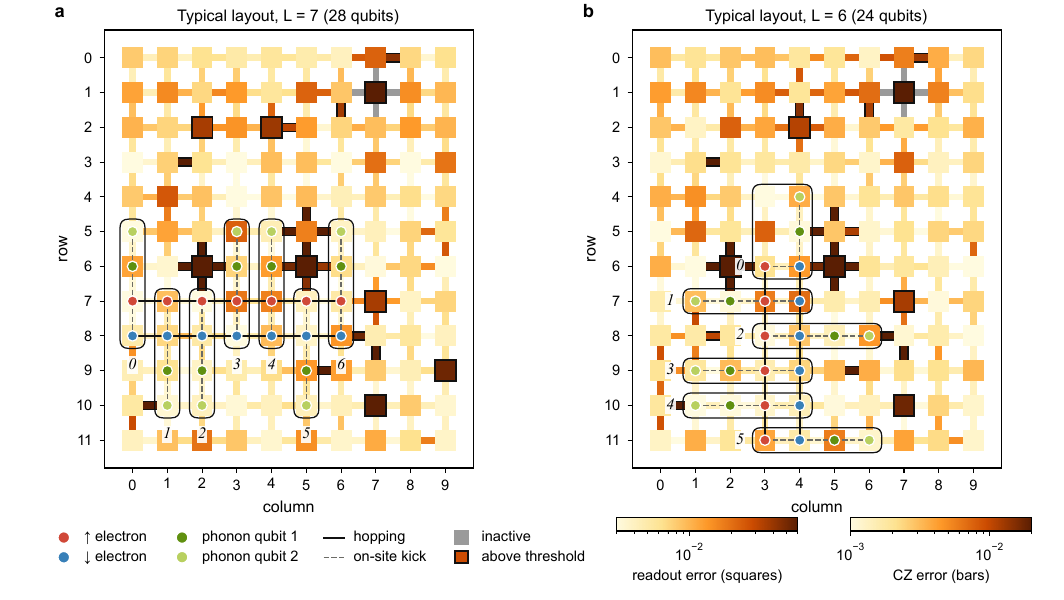}
\caption{\textbf{Examples of qubit layouts on ibm\_phoenix.} \textbf{a,} Chain of $L=7$ sites with 28 qubits. \textbf{b,} Chain of $L=6$ sites with 24 qubits. Red, blue and green circles mark the up-spin, down-spin and phonon qubits, respectively. Each frame encloses one site. Solid and dashed lines mark the couplers used for the hopping and for the on-site gates, respectively. The background colors show the readout error of each qubit and the CZ error of each coupler on a logarithmic scale. Black outlines mark the qubits and couplers excluded by the selection criteria.}
\label{fig:layout}
\end{figure}

The processor ibm\_phoenix is a $10\times12$ square lattice of qubits, numbered $q=10\cdot\mathrm{row}+\mathrm{column}$. Since the calibration of the device changes between runs, the layout was selected anew before every run by the following procedure. We excluded every qubit and coupler that failed one of four criteria in the latest calibration. These criteria are a CZ error below 1\%, a CZ duration below 100~ns, $T_1$ of at least $50~\mu$s and a readout error below 3\%. Among the layouts built only from the remaining qubits and couplers, we chose the one with the smallest sum of CZ errors. Supplementary Fig.~\ref{fig:layout} shows two examples of the resulting layouts, a horizontal layout for $L=7$ and a vertical layout for $L=6$.

\subsection{Error suppression}
\label{sec:S3.1}
All circuits were run with random Pauli twirling of the two-qubit gates~\cite{s2}, readout twirling and XY4 dynamical decoupling during idle intervals~\cite{s3}. The circuits of each run were shuffled at random and split over several jobs. Time points, couplings and reference circuits therefore sample the device noise of the same time window evenly.

On top of this suppression three error-mitigation steps are applied. The first is postselection on the conserved electron numbers (Section~\ref{sec:S3.2}). The second is the subtraction or normalization with a reference circuit that differs from the circuit of interest only by $g=10^{-3}$ (Section~\ref{sec:S3.3}). The third is zero-noise extrapolation by unitary folding of Trotter steps (Section~\ref{sec:S3.4}). To evaluate the error mitigation systematically, in the following subsections we switch these steps on one at a time and compare with the exact result of the same circuit.

\subsection{Symmetry-based postselection}
\label{sec:S3.2}
\begin{figure}[!htb]
\centering
\includegraphics[width=0.95\textwidth]{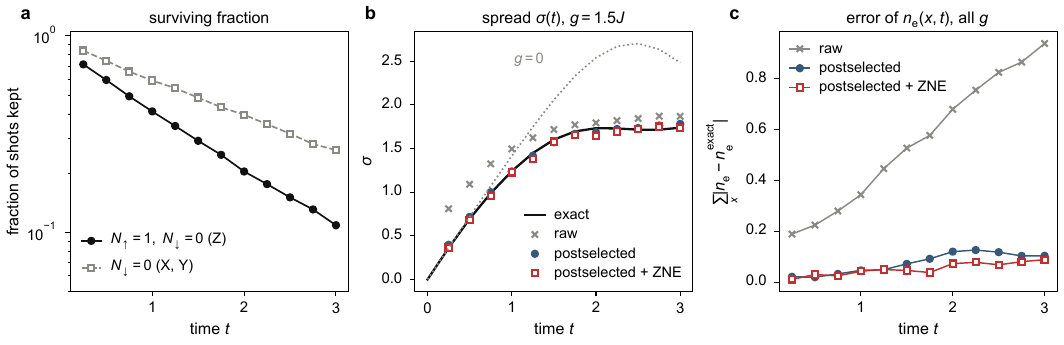}
\caption{\textbf{Symmetry-based postselection (Fig.~\ref{fig2} run).} \textbf{a,} Fraction of kept shots for the circuits measured in the $Z$ basis and for the circuits that measure the Green function. \textbf{b,} Spreading width $\sigma(t)$ at $g=1.5J$ for raw, postselected, and postselected and zero-noise extrapolated data. The line is the exact result. \textbf{c,} Deviation of the electron density from the exact result, averaged over couplings.}
\label{fig:ps}
\end{figure}

The ideal circuit conserves the total numbers of up-spin and down-spin electrons, $N_\uparrow=\sum_jn_{j\uparrow}$ and $N_\downarrow=\sum_jn_{j\downarrow}$. We discard every measurement such that $N_\uparrow$ or $N_\downarrow$ differs from the initial state. The fraction of the number of the surviving measurements decays exponentially with time (Supplementary Fig.~\ref{fig:ps}a). Supplementary Fig.~\ref{fig:ps}b shows the spreading width $\sigma(t)=[\sum_xx^2n_e(x,t)/\sum_xn_e(x,t)]^{1/2}$ at $g=1.5J$, where $n_e(x,t)$ is the up-spin density and $x$ is measured from the injection site. The raw data lie above the exact curve, because shots that have lost or gained an electron spread the distribution over the whole chain. After postselection the data agree with the exact curve and reproduce its fast initial spreading and its later saturation. Supplementary Fig.~\ref{fig:ps}c shows the same improvement for the full density profile at all couplings.

\subsection{Reference circuits}
\label{sec:S3.3}
\begin{figure}[!htb]
\centering
\includegraphics[width=0.95\textwidth]{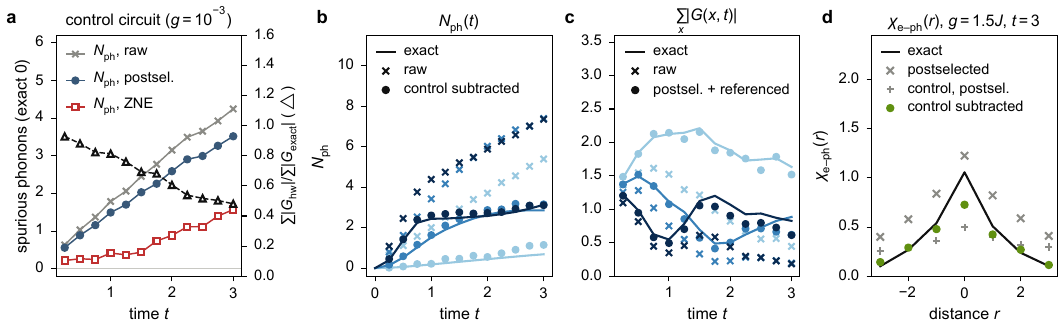}
\caption{\textbf{Reference-circuit subtraction and normalization (Fig.~\ref{fig2} run).} \textbf{a,} Spurious phonon population in the reference circuit ($g=10^{-3}$) and decay ratio of its Green function. \textbf{b,} Total phonon number for three couplings, raw and with the reference circuit subtracted. \textbf{c,} Magnitude of the Green function, raw and normalized with the reference circuit. \textbf{d,} Phonon distribution around the electron at $g=1.5J$ and $t=3$ for the coupled circuit, the reference circuit and their difference. Lines are the exact result.}
\label{fig:ctrl}
\end{figure}

Gate errors and the relaxation of the qubits create phonon excitations and reduce the magnitude of the measured Green function, even in the absence of electron--phonon coupling. We quantify both effects with a reference circuit. For every single-electron circuit with coupling $g$, the same job contains a reference circuit that consists of the same sequence of gates on the same qubits, with the coupling replaced by $g=10^{-3}J$. For this coupling the exact phonon number is negligible, so that all phonons measured in the reference circuit are created by noise. Since the two circuits differ only in the rotation angles of the electron--phonon term, the noise is expected to affect both circuits in the same way. Supplementary Fig.~\ref{fig:ctrl}a shows that the phonon number measured in the reference circuit increases with time and reaches 4.3 at $t=3$, whereas the magnitude of its Green function decreases below the exact value.

The phonon number of the reference circuit is subtracted from the phonon number of the circuit with coupling $g$ at the same time,
\begin{equation}
N_{\rm ph}^{\rm corr}(g,t)=N_{\rm ph}^{\rm device}(g,t)-N_{\rm ph}^{\rm device}(10^{-3}J,t),
\end{equation}
where $N_{\rm ph}=\sum_j\langle n_{{\rm ph},j}\rangle$ denotes the total phonon number (Supplementary Fig.~\ref{fig:ctrl}b). Up to $t=2$ the subtracted phonon number agrees with the exact result to within 0.3. At $t=3$ it exceeds the exact result by up to 0.5. The same subtraction is applied to the electron--phonon density correlation function $\chiep(r)=\sum_x\langle n_e(x)\,n_{\rm ph}(x+r)\rangle$ at every distance $r$ (Supplementary Fig.~\ref{fig:ctrl}d). At $g=1.5J$ and $t=3$ the subtracted correlation function reproduces the dependence of the exact result on $r$, whereas its value at $r=0$ remains below the exact value.

The Green function of the circuit with coupling $g$ is divided at every time step by the decay ratio of the reference circuit,
\begin{equation}
R(t)=\frac{\sum_x|G^{\rm device}_{\rm ref}(x,t)|}{\sum_x|G^{\rm exact}_{\rm ref}(x,t)|},
\end{equation}
where $G^{\rm device}_{\rm ref}$ and $G^{\rm exact}_{\rm ref}$ denote the measured and the exact Green function of the reference circuit, respectively (Supplementary Fig.~\ref{fig:ctrl}c).

\subsection{Zero-noise extrapolation (ZNE)}
\label{sec:S3.4}
\begin{figure}[!htb]
\centering
\includegraphics[width=0.95\textwidth]{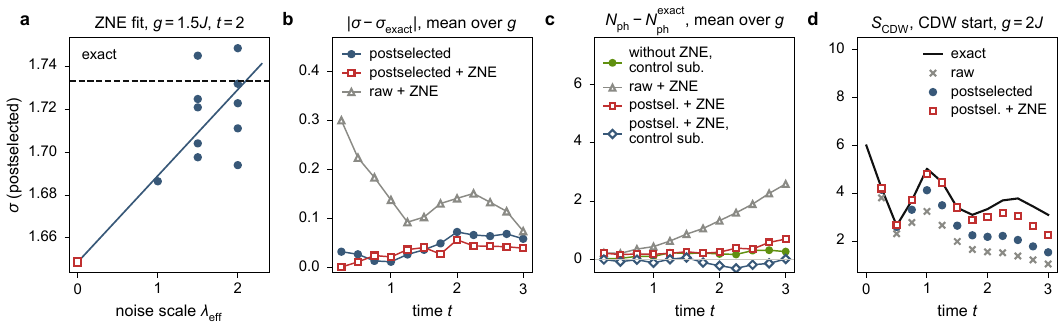}
\caption{\textbf{Zero-noise extrapolation.} \textbf{a,} Postselected spreading width at $g=1.5J$ and $t=2$ as a function of the noise scale factor, with the linear fit and its intercept. \textbf{b,} Deviation of $\sigma$ from the exact result, averaged over couplings. \textbf{c,} Deviation of the phonon number from the exact result for the different corrections. \textbf{d,} Charge structure factor $S_{\rm CDW}(t)$ of the Fig.~\ref{fig3} run, CDW initial state, $g=2J$.}
\label{fig:zne}
\end{figure}

For every time point we build circuits with amplified noise by unitary folding, in which randomly chosen Trotter steps $U_F$ are replaced with $U_FU_F^\dagger U_F$. The realized noise scale factor is $\lambda_{\rm eff}=1+2n_f/k$, where $n_f$ is the number of folded Trotter steps and $k$ the total number of Trotter steps. We use five folding variants at each of the nominal scale factors $\lambda=1.5$ and 2. A straight-line fit in $\lambda_{\rm eff}$, weighted by the shot numbers, is extrapolated to $\lambda_{\rm eff}=0$~\cite{s4} (Supplementary Fig.~\ref{fig:zne}a).

Applied after postselection, zero-noise extrapolation brings the electronic observables closer to the exact result (Supplementary Fig.~\ref{fig:zne}b). For the phonon number we use the subtraction of the reference circuit instead (Supplementary Fig.~\ref{fig:zne}c). Supplementary Fig.~\ref{fig:zne}d shows the charge structure factor $S_{\rm CDW}$ of the Fig.~\ref{fig3} run for raw data, after postselection, and after postselection with extrapolation. Each step moves the data closer to the exact result.

\begin{table}[!htb]
\centering
\footnotesize
\setlength{\tabcolsep}{8pt}
\begin{tabular}{llc}
\hline
Experiment & Figure & Shots per circuit\\
\hline
Single electron, reduced density matrix & Fig.~\ref{figent} & 20,000\\
Single electron, spreading & Fig.~\ref{fig2} & 70,000\\
Single electron, Green function & Fig.~\ref{fig2}d & 70,000\\
Single electron, mid-circuit measurements & Fig.~\ref{fig2} & 70,000\\
Single electron, three phonon qubits per site & Extended Data Fig.~\ref{edn7} & 70,000\\
Half filling, structure factors & Figs.~\ref{fig3}a--c and \ref{figph}c,d & 70,000\\
Half filling, Green function & Fig.~\ref{fig3}d,e & 70,000\\
Half filling, $U=2J$ and $6J$ & Fig.~\ref{fig3}a & 70,000\\
Half filling, mid-circuit measurements & Fig.~\ref{figph}e,f & 70,000\\
Half filling, reduced density matrix & Fig.~\ref{figph}b and Figs.~\ref{figS:rho1}--\ref{figS:rho3} & 10,000\\
\hline
\end{tabular}
\caption{Number of shots per circuit of the experiments on ibm\_phoenix. The values refer to the circuits without folding. Every folded circuit of the zero-noise extrapolation was executed with 14,000 shots. The reduced density matrix of the CDW initial state at half filling was measured with 20,000 shots per circuit.}
\label{tab:shots}
\end{table}

\section{Effect of the finite number of phonon qubits}
\label{sec:S4}

In the experiments of the main text each phonon mode is encoded in $N_\mathrm{q}=2$ qubits, which restricts the phonon number to $n\le2^{N_\mathrm{q}}-1=3$. We examine the effect of this restriction in two complementary ways. Tensor-network simulations of the circuits determine the dependence of the observables on the maximum phonon number up to convergence, which lies beyond the number of phonon qubits accessible in the experiment. An additional experiment with three phonon qubits per site ($n\le7$) tests the simulated dependence directly.

\subsection{Tensor-network simulation}

We simulate the circuits of main-text Figs.~\ref{fig2} and \ref{fig3} with the phonon number of each mode restricted to $n\le n_\mathrm{max}$, for $n_\mathrm{max}$ up to 31 ($N_\mathrm{q}=5$), where $n_\mathrm{max}=3$ corresponds to the circuits of the experiment. The simulation uses matrix product states and time-evolving block decimation with a discarded weight of $10^{-9}$ and a bond dimension of up to $\chi=1024$. For $n_\mathrm{max}=3$ it agrees with the exact state-vector result to within $10^{-3}$. At half filling $S_\mathrm{CDW}$ obtained with $\chi=1024$ differs from the result with $\chi=2048$ by less than $10^{-3}$.

The result is summarized in Extended Data Fig.~\ref{ed2}. For a single electron two phonon qubits leave the spreading unchanged at weak coupling. At strong coupling they limit the number of phonons in the cloud, so that the electron is less dressed and spreads faster than in the converged circuit (Extended Data Fig.~\ref{ed2}a,b). The slowing measured in main-text Fig.~\ref{fig2}c is therefore a lower bound on the slowing of the converged circuit. At half filling two phonon qubits reduce $S_\mathrm{CDW}$ of the CDW initial state at intermediate and strong coupling, since the doubly occupied and the empty sites displace their phonon modes from the initial time (Extended Data Fig.~\ref{ed2}c). The increase of $S_\mathrm{CDW}$ with the coupling therefore sets in at a larger coupling than in the converged circuit, in accordance with the shift of the zero of $U_\mathrm{eff}$ from $\sqrt2\,J$ to $1.53J$.

\subsection{Experiment with three phonon qubits per site}

The simulation predicts that the slowing of a single electron at strong coupling increases with the number of phonon qubits. We test this prediction experimentally with $N_\mathrm{q}=3$ phonon qubits per site, for which $n\le7$ (Extended Data Fig.~\ref{edn7}). The chain consists of $L=7$ sites and 28 qubits, where each site comprises one electron qubit and three phonon qubits. In this circuit the phonon qubits remain in the eigenbasis of $\hat x_j$ during the evolution, whereas the transformation $V$ to the Fock basis is applied once before the measurement. One Trotter step requires 24 CZ gates per site for the phonon and electron--phonon terms, compared with 10 CZ gates for $N_\mathrm{q}=2$, which restricts the evolution to shorter times. At strong coupling the normalized spreading measured with $N_\mathrm{q}=3$ lies below the value measured with $N_\mathrm{q}=2$, in agreement with the simulation. The experiment thus confirms that the saturation of the slowing in main-text Fig.~\ref{fig2}c originates from the finite number of phonon qubits.

\section{Tensor-network benchmark of the ground-state phase boundary}
\label{sec:S6}
\begin{figure}[!htb]\centering
\includegraphics[width=0.95\textwidth]{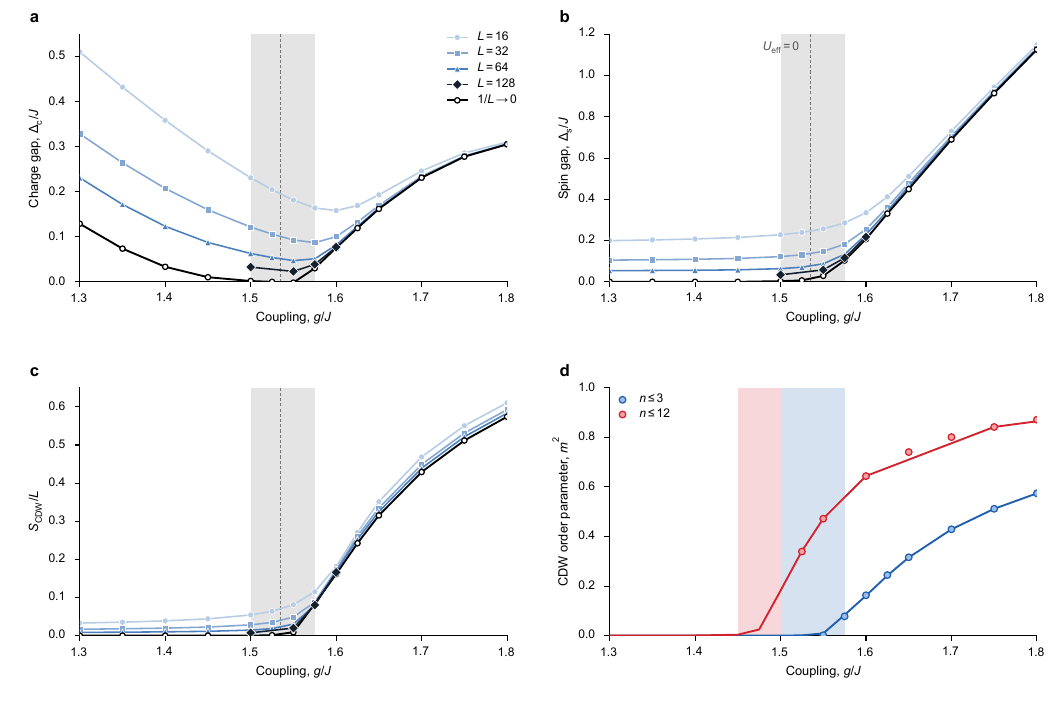}
\caption{\textbf{Ground-state phase boundary from DMRG.} Static Hubbard--Holstein chain at half filling ($U=4J$, $\omega_0=J$).
\textbf{a--c,} Charge gap $\Delta_\mathrm{c}$ (\textbf{a}), spin gap $\Delta_\mathrm{s}$ (\textbf{b}), and charge structure factor per site $S_\mathrm{CDW}/L$ (\textbf{c}) computed with the experimental phonon truncation ($n\le3$) for chain lengths $L=16$ to $128$, together with their extrapolation to $1/L\to0$ (black circles). The gray band marks the transition region from the closing of the Mott charge gap to the onset of CDW order, and the vertical dashed line indicates $\ue=0$.
\textbf{d,} CDW order parameter $m^2$ comparing the experimental truncation ($n\le3$, blue, up to $L=128$) with a larger phonon cutoff ($n\le12$, red, up to $L=32$). Circles show $m^2$ at the largest simulated system size, lines show the extrapolated $S_\mathrm{CDW}/L$, and shaded bands indicate the corresponding phase-boundary regions.}
\label{fig:dmrg}
\end{figure}

To benchmark the dynamical crossover observed in main-text Fig.~\ref{fig3}a against the equilibrium ground-state phase diagram, we compute the ground state of the static Hamiltonian [Eq.~(\ref{eq:HH})] at half filling ($U=4J$, $\omega_0=J$, open boundary conditions) using the density-matrix renormalization group (DMRG)~\cite{white} implemented in TeNPy~\cite{tenpy,tenpy1}. The matrix product state alternates electron and phonon sites with a maximum bond dimension of $\chi=400$ and conserves total electron number $N$ and spin projection $S^z$. From the lowest-energy states $E(N,S^z)$, we extract the spin gap $\Delta_\mathrm{s}=E(L,1)-E(L,0)$ and the charge gap $\Delta_\mathrm{c}=E(L+2,0)-E(L,0)-U$, together with the charge structure factor $S_\mathrm{CDW}$ and the local CDW order parameter $m=|\langle(-1)^j(n_j-1)\rangle|$ averaged over the central half of the chain. A finite $m$ appears where the calculation converges to one of the two degenerate charge patterns. Calculations are performed for chain lengths $L=16$, 32, 64, and 128 under the experimental phonon cutoff ($n\le3$) with an energy convergence tolerance of $10^{-9}$ ($10^{-8}$ for $L=128$ near the transition), and extrapolated to $1/L\to0$ via polynomial fits over the three largest system sizes (Fig.~\ref{fig:dmrg}a--c).

In the extrapolation, the Mott charge gap closes near $g\approx1.50J$, while long-range CDW order ($m>0$ and finite $S_\mathrm{CDW}/L$) sets in between $g=1.55J$ and $1.575J$. Within this narrow intermediate window ($1.50J\lesssim g\lesssim1.575J$), the spin gap opens while both the charge gap and CDW order parameter vanish within numerical accuracy, consistent with previous reports of a narrow intervening metallic regime in one dimension~\cite{r4,fehske,hohenadler}. Overall, the ground-state Mott--CDW boundary for $n\le3$ lies at $g\approx1.5$--$1.6J$, in close agreement with both the sign reversal of the effective interaction ($\ue=0$ at $g\approx1.53J$) and the dynamical crossover measured on the six-site chain (where exact diagonalization similarly places the fidelity-susceptibility peak at $g=1.65J$). Increasing the phonon cutoff to $n\le12$ ($L=16$, 32) shifts the onset of CDW order downward by less than $0.1J$, to $g\approx1.475$--$1.50J$ (Fig.~\ref{fig:dmrg}d).

\section{Analytical and reference calculations}
\label{sec:refcalc}

\subsection{Franck--Condon sub-bands}
\label{sec:refcalc.1}
The red lines in main-text Fig.~\ref{fig2}d for $g=1.5J$ and $2.5J$ are obtained in the strong-coupling limit, in which the phonon mode on the site of the electron is governed by $h=\omega_0\nph+g\,\hat x$. In the space $n\le3$, this operator has four levels $E_m$ with eigenstates $|m\rangle$, whose overlaps with the phonon vacuum, $w_m=|\langle0|m\rangle|^2$, play the role of Franck--Condon factors. To first order in the hopping, every level yields the sub-band
\begin{equation}
E_m(k)=E_m-2J\,w_m\cos k,
\end{equation}
which carries the spectral weight $w_m$. The lowest sub-band corresponds to the polaron band, whereas the sub-band with the largest weight corresponds to the most intense branch of the measured spectrum. Because the coupling at $g=1.5J$ is comparable to the hopping, the strong-coupling description holds only approximately there. The number of sub-bands is set by the restriction $n\le3$; for an unrestricted phonon number, the levels form an equidistant series with spacing $\omega_0$.

\subsection{Effective mass of the polaron}
\label{sec:refcalc.mass}
The inverse effective mass $m/m^*$ shown in Fig.~\ref{fig2}c of the main text is extracted from the lowest band of a single electron in the Holstein model (Eq.~(\ref{eq:H})). The local phonon occupation is truncated to $n\le3$ per site, as in the experiment. Because the Hamiltonian is translationally invariant, the total crystal momentum $k$ of the electron--phonon system is conserved. Working in the rest frame of the electron, we define basis states $|\{m_r\}\rangle$ specifying the phonon occupation $m_r$ at distance $r$ from the electron. Within each momentum sector $k$, the Hamiltonian takes the form
\begin{equation}
H_k = \omega_0\sum_r \hat{m}_r + g\,\hat{x}_0 - J\left(e^{ik}S + e^{-ik}S^\dagger\right),
\end{equation}
where $\hat{x}_0$ is the phonon displacement at the electron site and $S$ shifts the phonon configuration by one lattice site, capturing the recoil of the phonon cloud during electron hopping. We retain phonon modes across $N_c=8$ sites around the electron with periodic boundary conditions and compute the ground-state energy $E_0(k)$ via exact diagonalization. The inverse effective mass is determined from the band curvature at $k=0$,
\begin{equation}
\frac{m}{m^*} = \frac{1}{2J}\left.\frac{\partial^2 E_0(k)}{\partial k^2}\right|_{k=0},
\end{equation}
which normalizes to unity for the bare tight-binding dispersion $-2J\cos k$.

\subsection{Mean-field hole dispersion}
\label{sec:refcalc.2}
The red lines in main-text Fig.~\ref{fig3}d,e correspond to a mean-field description in which a hole moves in the static charge and phonon configuration of the initial state. On the CDW side, the even sites are doubly occupied and the odd sites are empty, with the phonon modes displaced in opposite directions. An up-spin electron thereby experiences the on-site energies $\epsilon_\mathrm{even}=U+g\langle\hat x\rangle_\mathrm{even}$ and $\epsilon_\mathrm{odd}=g\langle\hat x\rangle_\mathrm{odd}$, which yield the two bands
\begin{equation}
\epsilon_\pm(k)=\bar\epsilon\pm\sqrt{\Delta^2+4J^2\cos^2k},\qquad\bar\epsilon=\frac{\epsilon_\mathrm{odd}+\epsilon_\mathrm{even}}{2},\qquad\Delta=\frac{\epsilon_\mathrm{odd}-\epsilon_\mathrm{even}}{2}.
\end{equation}
The line in main-text Fig.~\ref{fig3}e shows the lower band $\epsilon_-(k)$, which has the periodicity $\pi$ and contains no adjustable parameter. On the Mott side, the charge is uniform, so that the line in main-text Fig.~\ref{fig3}d shows $-2J\cos k$ shifted by a constant. Owing to the finite energy resolution, the comparison concerns the periodicity of the dispersion rather than its width.

\subsection{Energy balance of phonon-number sectors}
\label{sec:refcalc.3}
The regression slope $\mathrm{d}S_\mathrm{CDW}/\mathrm{d}N_\mathrm{ph}$ in Extended Data Fig.~\ref{edph}b changes sign at $g\approx1.1J$ in the exact circuit simulation, well below the zero of $\ue$ at $g\approx1.53J$. This sign change originates from the energy balance of pair dissociation. In the initial CDW state, the phonon modes of a doubly occupied site and an empty site are displaced. When an electron hops out of a doubly occupied site, both sites become singly occupied ($d=0$), leaving the two displaced phonon modes vibrating with total energy $2\omega_0\bar n$, where $\bar n$ denotes the mean phonon number of a displaced mode. At the same time, breaking the on-site pair releases the effective interaction energy $\ue=U-2\varepsilon_b$. For $U-2\varepsilon_b>2\omega_0\bar n$, pair dissociation releases excess energy into additional phonon excitations, so shots with high $N_\mathrm{ph}$ correspond to broken pairs and reduced CDW correlations. Conversely, for $U-2\varepsilon_b<2\omega_0\bar n$, dissociating a bound pair requires absorbing energy from excited phonon modes, concentrating intact pairs in high-$N_\mathrm{ph}$ sectors. For an unrestricted phonon Hilbert space, $\omega_0\bar n=\varepsilon_b$, so the two energies balance at $g=J$; for $n\le3$, they balance at $g\approx1.09J$, in agreement with the measured sign reversal. The experimental slopes agree closely with the exact curve for $g\ge J$, while showing a slight attenuation in magnitude at $g=0.5J$ due to residual device noise.

\subsection{Exact state-vector simulations}
\label{sec:refcalc.4}
The exact values for every circuit are obtained by noiseless state-vector evolution of the same gate sequence. For a single electron, we simulate chains of length $L=7$, 9 and 11; at half filling, we use $L=6$. The joint probability distributions required for $\chiep(r)$ and for the phonon-number-resolved observables are computed directly from the same state vectors.

\section{Quantum state tomography and entanglement witness}
\label{sec:tomo}
This section describes the reconstruction of the reduced density matrices shown in main-text Fig.~\ref{figph}b and Supplementary Figs.~\ref{figS:rho1}--\ref{figS:rho3}, and defines the entanglement witness used to certify electron--phonon entanglement.

\subsection{Measured subsystem and measurement settings}
We probe a subsystem comprising the up-spin electron and the local phonon modes on a pair of sites, either neighboring sites $(0,1)$ or next-nearest-neighbor sites $(0,2)$, while tracing out all remaining degrees of freedom (Supplementary Fig.~\ref{figS:rho1}a). After postselection on the subspace with a single up-spin electron on the pair ($n_{A\uparrow}+n_{B\uparrow}=1$), the electronic subsystem forms an effective two-level system spanned by $|L\rangle$ and $|R\rangle$, corresponding to the electron occupying the left or right site of the pair. Because each local phonon mode is encoded in two qubits ($n\le3$), the reduced density matrix $\rho$ has dimension $2\times4\times4=32$.

The electronic two-level subsystem is measured in three orthogonal Pauli bases. First, direct readout in the computational basis yields $\sigma_z$. Second, applying the number-conserving beam-splitter gate $U_\mathrm{BS}=\exp[-i(\pi/4)(XX+YY)/2]$ to the two up-spin qubits prior to readout yields $\sigma_x$. Third, applying a phase gate $S$ to the right up-spin qubit before $U_\mathrm{BS}$ yields $\sigma_y$. For a pair at distance 2, a fermionic swap gate~\cite{s_kivlichan} first exchanges the up-spin modes of the middle site (1) and the right site (2) so that the pair becomes adjacent. Each of the four phonon qubits is independently measured in the $X$, $Y$ or $Z$ basis, resulting in $3\times3^4=243$ measurement settings per density matrix. Each setting is executed with 10,000 shots, or 20,000 shots for the CDW initial state (Supplementary Table~\ref{tab:shots}).

\subsection{Density-matrix reconstruction}
We retain shots satisfying global particle-number conservation ($N_\uparrow=N_\downarrow=3$) and single up-spin occupancy on the target pair ($n_{A\uparrow}+n_{B\uparrow}=1$). The reduced density matrix is reconstructed via linear inversion~\cite{s_james},
\begin{equation}
\rho=\frac{1}{32}\sum_{\tau,P}\langle\tau\otimes P\rangle\,\tau\otimes P,
\end{equation}
where $\tau\in\{I,\sigma_x,\sigma_y,\sigma_z\}$ acts on the electronic two-level space and $P\in\{I,X,Y,Z\}^{\otimes4}$ runs over all four-qubit phonon Pauli strings, with each expectation value averaged over all settings that measure it. For visualization in main-text Fig.~\ref{figph}b and Supplementary Figs.~\ref{figS:rho1}--\ref{figS:rho3}, $\rho$ is projected onto the closest physical (positive semidefinite, unit-trace) density matrix in the Frobenius norm~\cite{s_smolin}.

\subsection{Entanglement witness}
Entanglement between the electron and the phonons is quantified by the negativity $\mathcal{N}(\rho)$~\cite{s_vidal}, defined as the sum of the absolute values of the negative eigenvalues of the partial transpose $\rho^{T_\mathrm{e}}$ with respect to the electron. For any normalized vector $|v\rangle$, the expectation value
\begin{equation}
W=\langle v|\rho^{T_\mathrm{e}}|v\rangle
\end{equation}
is non-negative for all separable states~\cite{s_peres,s_horodecki,s_guhne}. A negative value of $W$ (equivalently, $-W>0$) therefore certifies electron--phonon entanglement, and $-W\le\mathcal{N}(\rho)$ provides a lower bound on the negativity. Because $W$ is linear in $\rho$, we evaluate it directly on the unprojected linear-inversion matrix to avoid bias from physical-state projection.

To determine $|v\rangle$ without theoretical bias, the shots of each measurement setting are randomly split into two equal halves. The first half is used to construct a physical density matrix, from which $|v\rangle$ is extracted as the eigenvector of its partial transpose corresponding to the minimum eigenvalue. The witness $W$ is then evaluated on the linear-inversion density matrix reconstructed from the statistically independent second half. Mean values and uncertainties are obtained over 20 random data splits.

\begin{figure}[p]\centering
\includegraphics[width=0.88\textwidth]{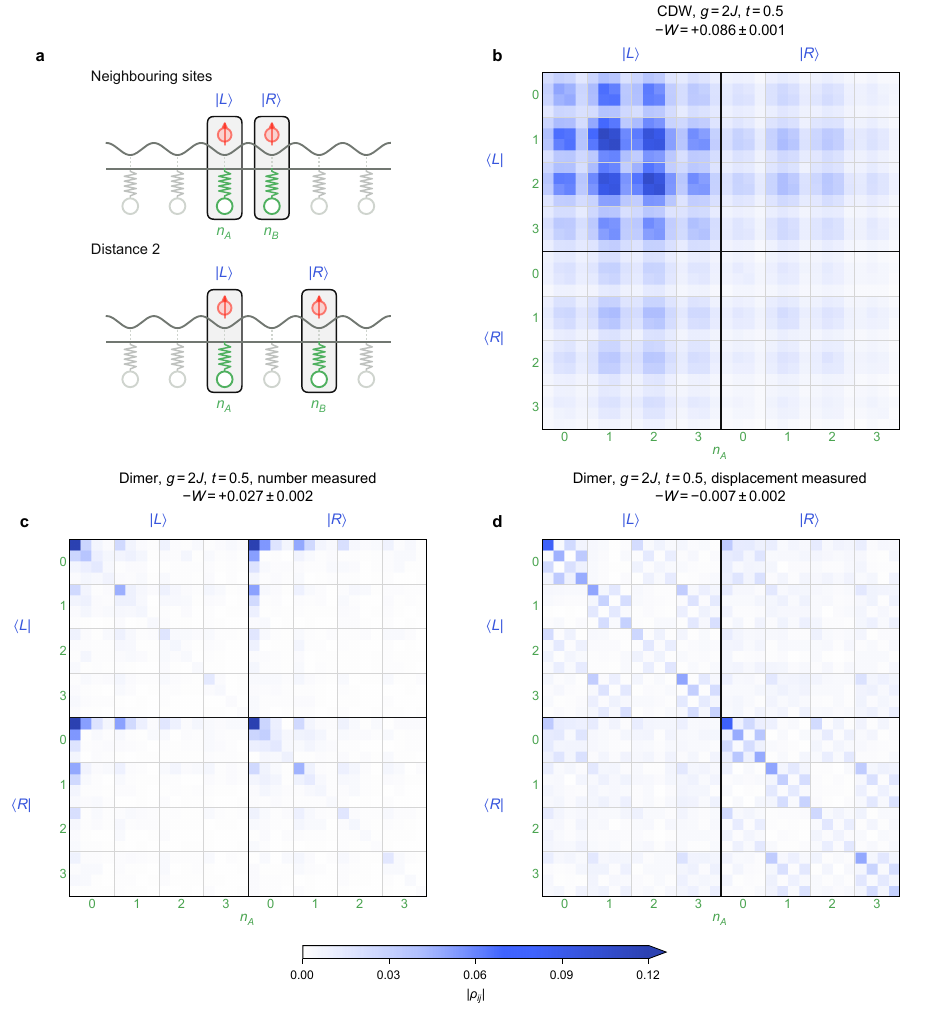}
\caption{\textbf{Measured density matrices of an electron and the phonons at half filling.}
\textbf{a,} Schematic of the measured subsystem. The subsystem consists of the spin-up electron on two sites and of the phonon modes of these two sites, whereas all other degrees of freedom are traced out (gray). The states $|L\rangle$ and $|R\rangle$ denote the electron on the left and on the right site, and $n_A$ and $n_B$ denote the phonon numbers of the left and of the right site. The two sites are either neighboring sites or sites at distance 2.
\textbf{b,} Absolute values of the elements of the reduced density matrix $\rho$ on ibm\_phoenix for the CDW initial state at $g=2J$ and $t=0.5$, for sites 0 and 1. The electron resides predominantly on one site. The phonon vacuum is nearly empty, and the weight is concentrated at phonon numbers 1 and 2 of both sites, which corresponds to displaced phonon modes.
\textbf{c, d,} Reduced density matrix of the dimer initial state at $g=2J$ and $t=0.5$ for sites 0 and 1, with the phonon qubits measured after the first Trotter step in the number basis (\textbf{c}) and in the displacement basis (\textbf{d}).}
\label{figS:rho1}
\end{figure}

\begin{figure}[p]\centering
\includegraphics[width=0.74\textwidth]{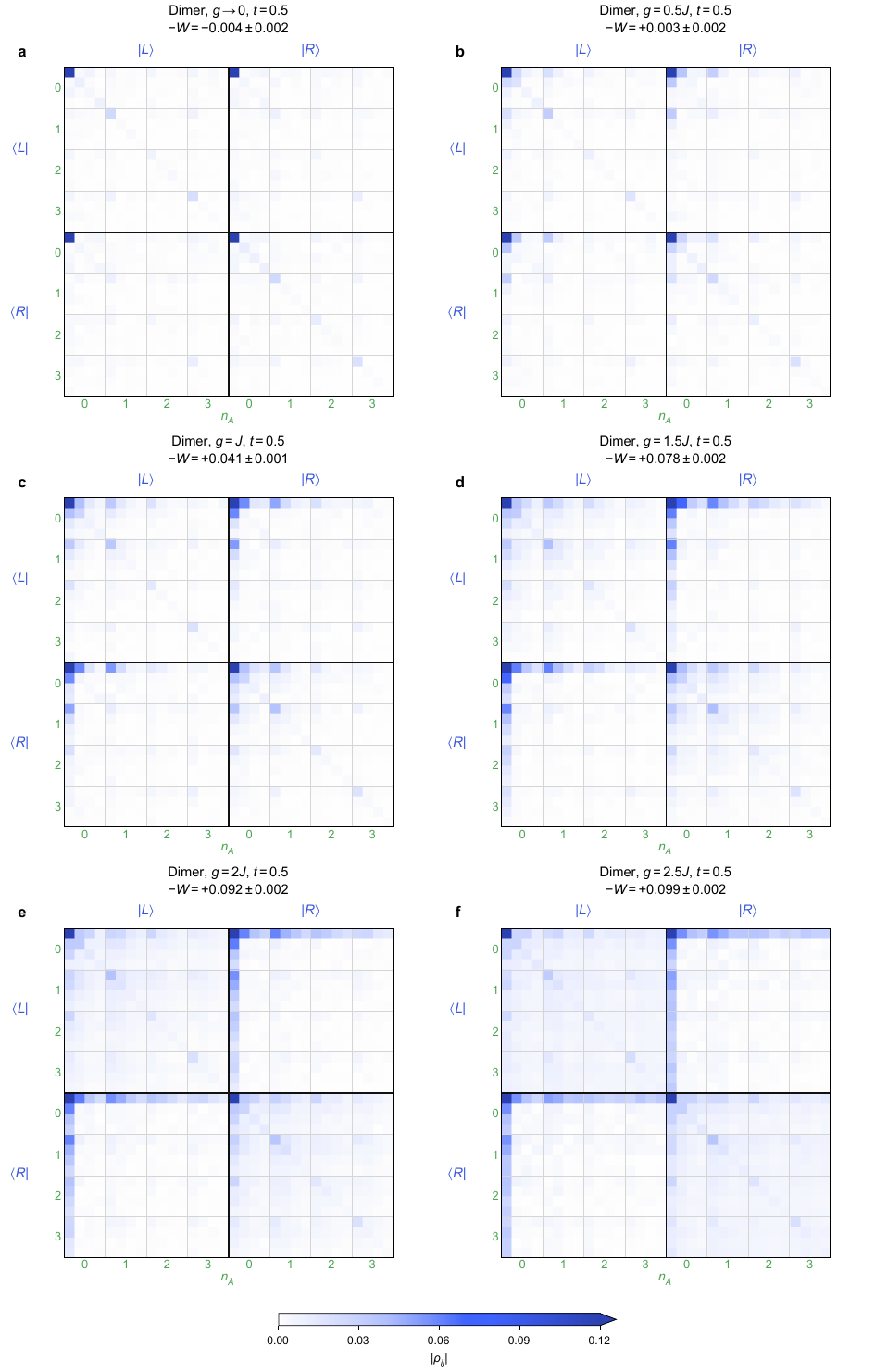}
\caption{\textbf{Measured density matrices as a function of coupling.}
\textbf{a--f,} Reduced density matrix of the dimer initial state at $t=0.5$ for sites 0 and 1, with $g\to0$ (\textbf{a}), $g=0.5J$ (\textbf{b}), $g=J$ (\textbf{c}), $g=1.5J$ (\textbf{d}), $g=2J$ (\textbf{e}) and $g=2.5J$ (\textbf{f}).
For $g\to0$ only the elements of the phonon vacuum are occupied, which corresponds to a product state of the electron and the phonons.
With increasing coupling the off-diagonal blocks acquire elements between the phonon vacuum and states with phonons.}
\label{figS:rho2}
\end{figure}

\begin{figure}[p]\centering
\includegraphics[width=0.74\textwidth]{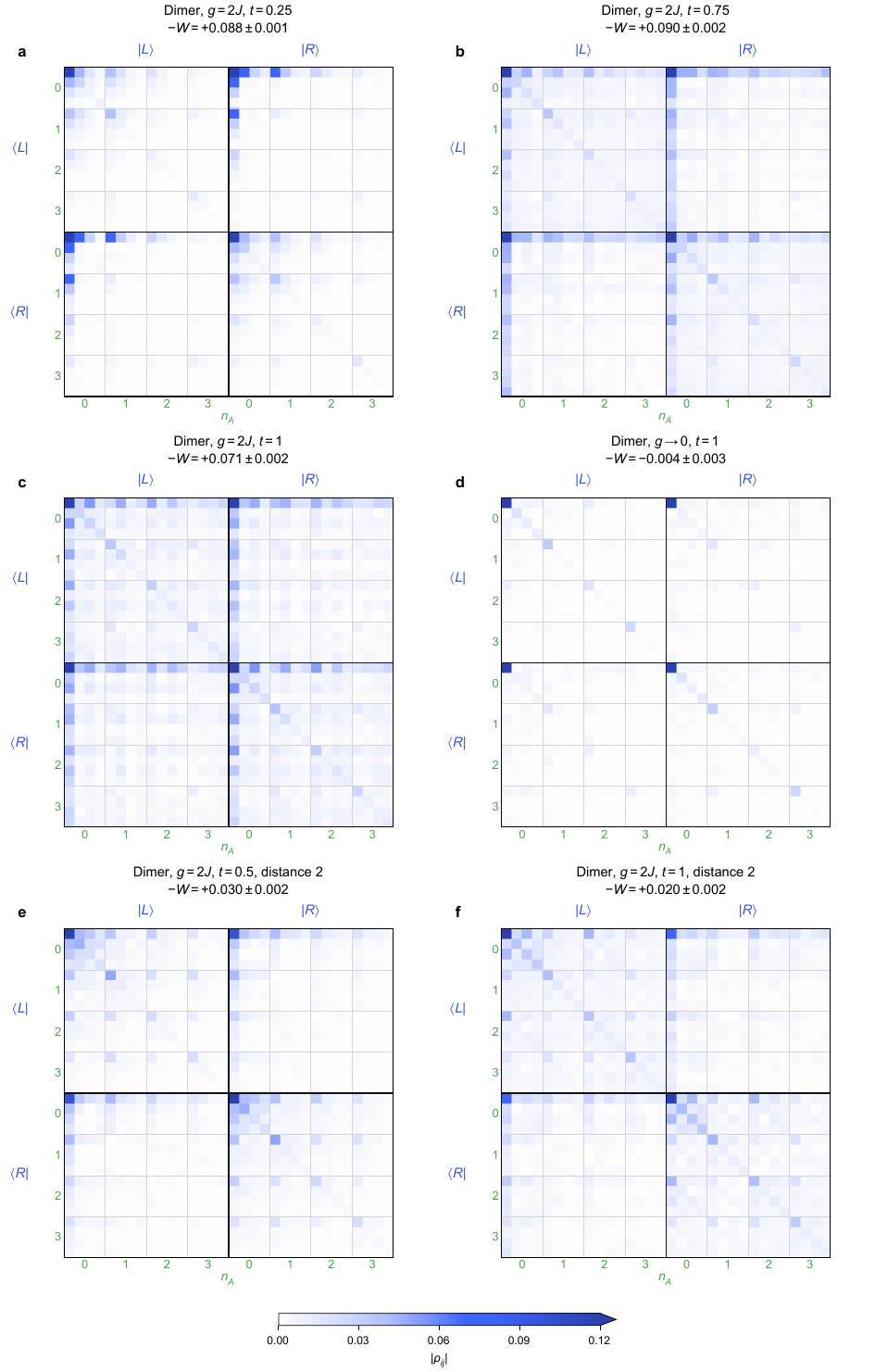}
\caption{\textbf{Measured density matrices as a function of time and of distance.}
\textbf{a--c,} Reduced density matrix of the dimer initial state at $g=2J$ for sites 0 and 1 at $t=0.25$ (\textbf{a}), $t=0.75$ (\textbf{b}) and $t=1$ (\textbf{c}).
\textbf{d,} Reference without coupling, $g\to0$, at $t=1$.
\textbf{e, f,} Reduced density matrix at $g=2J$ for sites 0 and 2 at $t=0.5$ (\textbf{e}) and $t=1$ (\textbf{f}). Site 1 is traced out.}
\label{figS:rho3}
\end{figure}

For the dimer initial state at $t=0.5$ on sites 0 and 1, we obtain $-W=0.003$, 0.041, 0.078, 0.092 and 0.099 for $g=0.5J$, $J$, $1.5J$, $2J$ and $2.5J$, respectively, with standard deviations of approximately 0.002 (Supplementary Fig.~\ref{figS:rho2}). The uncoupled reference circuit ($g\to0$) yields $-W=-0.004\pm0.002$, consistent with a separable product state. For the CDW initial state at $g=2J$ and $t=0.5$, we find $-W=0.086\pm0.001$ (main-text Fig.~\ref{figph}b and Supplementary Fig.~\ref{figS:rho1}b). When a single mid-circuit measurement of the phonons is applied after the first Trotter step to the dimer state at $g=2J$, the witness decreases to $-W=0.027\pm0.002$ for phonon-number readout and to $-W=-0.007\pm0.002$ for displacement readout (Supplementary Fig.~\ref{figS:rho1}c,d). Electron--phonon entanglement thus remains certified under number monitoring, whereas the witness detects none under displacement monitoring. This asymmetry between the two measurement bases reflects the distinct physical roles of number and displacement readouts.

\clearpage

\clearpage

\renewcommand{\refname}{Supplementary references}

\end{document}